\pdfoutput=1
\documentclass[11pt,a4paper]{article}
\usepackage[margin=1in]{geometry}
\usepackage[round,authoryear]{natbib}
\usepackage{algorithm}
\usepackage{algpseudocode}

\usepackage{amsmath,amssymb,amsthm,mathtools}
\usepackage{graphicx}
\usepackage{booktabs,tabularx,enumitem}
\usepackage[hidelinks]{hyperref}

\DeclareMathOperator{\Prob}{\mathbb{P}}
\DeclareMathOperator{\E}{\mathbb{E}}
\DeclareMathOperator{\Var}{Var}
\DeclareMathOperator{\Cov}{Cov}
\DeclareMathOperator{\MMD}{MMD}
\DeclareMathOperator{\CDD}{CDD}
\DeclareMathOperator{\esssup}{ess\,sup}
\DeclareMathOperator{\median}{median}
\DeclareMathOperator{\supp}{supp}

\newcommand{\R}{\mathbb{R}}

\newcommand{\cA}{\mathcal{A}}
\newcommand{\cC}{\mathcal{C}}
\newcommand{\cH}{\mathcal{H}}
\newcommand{\cL}{\mathcal{L}}
\newcommand{\ind}{\mathbb{I}}
\newcommand{\diff}{\,\mathrm{d}}

\newcommand{\Pcond}[2]{P_{Z\mid #1,#2}}
\newcommand{\convP}{\xrightarrow{\Prob}}
\newcommand{\convD}{\xrightarrow{d}}

\newtheorem{theorem}{Theorem}[section]
\newtheorem{proposition}[theorem]{Proposition}
\newtheorem{lemma}{Lemma}[section]

\theoremstyle{definition}

\newtheorem{assumption}{Assumption}

\theoremstyle{remark}
\newtheorem{remark}{Remark}[section]

\title{Statistical Inference for Conditional Group Fairness via Adaptive-Bandwidth MMD}
\author{%
  Youwu Lin$^{1,2,}$\thanks{Corresponding author. Email: \href{mailto:lyw015813@126.com}{\texttt{lyw015813@126.com}}}\hspace{0.85em}and\hspace{0.55em}Cenfa Lu$^{2}$\\[0.6em]
  {\small\itshape $^{1}$\,Peking University, Beijing 100871, P.R.\ China}\\
  {\small\itshape $^{2}$\,Guilin University of Electronic Technology, Guilin 541002, P.R.\ China}
}
\date{}

\begin{document}
\maketitle

\begin{abstract}
Assessing conditional group fairness is essential for
the responsible use of algorithmic decision systems.
However, audits based on conditional means can overlook
substantial distributional disparities, while statistical
significance alone cannot establish whether such disparities
exceed practically acceptable thresholds.
Reliable auditing therefore requires both distributional
discrepancy measures and valid statistical inference.
Maximum mean discrepancy (MMD) provides a natural measure
of distributional disparity, but inference is complicated
by the estimation of kernel bandwidths and, where
applicable, stratum weights from the same evaluation sample. We develop a unified inferential framework for conditional
group fairness via adaptive-bandwidth MMD.
We establish a regime-dependent dichotomy in the effects
of bandwidth and weight estimation.
Under fixed alternatives, these estimation effects can
alter the first-order asymptotic variance, whereas under
exact conditional fairness, the adaptive estimator remains
asymptotically equivalent to its oracle counterpart.
We construct consistent plug-in variance estimators and
establish nonparametric bootstrap consistency under fixed
alternatives.
We further develop a finite-sample exact permutation test
for conditional fairness and one-sided confidence bounds
for detecting violations and certifying approximate
fairness.
Simulations demonstrate substantial inferential distortions
when estimation uncertainty is ignored.
Audits across four benchmark datasets reveal persistent
distributional disparities despite substantial reductions
in conditional mean differences, highlighting the
importance of distributional fairness auditing in
algorithmic decision-making.
\end{abstract}


\section{Introduction}
\label{sec:intro}

Automated prediction and scoring systems increasingly guide high-stakes decisions in credit underwriting, higher-education admissions, labor markets, healthcare allocation, and criminal justice \citep{corbettdavies2017algorithmic,johndrow2019algorithm}.
Quantitative fairness auditing often starts with marginal criteria such as demographic parity, which requires statistical independence between model outputs and a protected attribute \citep{dwork2012fairness}.
However, marginal parity ignores legitimate explanatory covariates and can mask severe within-stratum disparities through Simpson's paradox \citep{kamiran2013quantifying,ghassemi2025auditing}.
Conditional group fairness criteria address this limitation by conditioning on legitimate covariates, true labels, or risk tiers.
Prominent examples include conditional demographic parity \citep{kamiran2013quantifying,corbettdavies2017algorithmic}, equalized odds \citep{hardt2016equality}, equal opportunity, and sufficiency \citep{chouldechova2017fair}.
When models output continuous risk scores, regression predictions, or multivariate vectors $Z\in\R^d$, comparing conditional means alone is insufficient.
Two protected groups can share identical conditional means while differing substantially in dispersion, skewness, or tail behavior \citep{chzhen2022minimax,ghassemi2025auditing}, creating hidden disparities whenever downstream decisions depend on thresholds, risk tiers, or quantiles.

Recent work has formalized distributional measures of conditional group disparity, but key inferential gaps remain.
\citet{ghassemi2025auditing} introduced the $\ell_p$-aggregated conditional demographic disparity ($\CDD_{\ell_p}$) framework and proposed Wasserstein- and Sinkhorn-based penalties for fair training.
Their analysis targets point estimation and regularized optimization rather than sampling distributions, standard errors, confidence intervals, or hypothesis tests.
Moreover, empirical Wasserstein distances suffer from the curse of dimensionality, converging at rate $O(n^{-1/d})$ for $d\ge 3$ \citep{fournier2015rate}, while Sinkhorn approximations add entropic bias.
Separate statistical fairness testing methods offer permutation tests for conditional means \citep{diciccio2020evaluating} or asymptotic tests based on optimal transport projections \citep{si2021testing,taskesen2021statistical}.
These procedures either restrict attention to first moments or rely on fixed-cost transport rather than adaptive kernel discrepancies.

Maximum Mean Discrepancy (MMD) \citep{sriperumbudur2010hilbert,gretton2012kernel} provides an attractive distributional distance within the $\CDD_{\ell_p}$ family.
With a bounded characteristic kernel, unbiased MMD U-statistics achieve dimension-free $O_p(n^{-1/2})$ estimation regardless of output dimension $d$.
In practice, kernel auditing almost always selects the bandwidth from the evaluation sample, typically via the pairwise-distance median heuristic \citep{gretton2012kernel,garreau2018large}.
Empirical stratum frequencies are likewise used to estimate unknown population stratum weights.
This paper develops a unified statistical inference theory for conditional MMD fairness estimators when both the bandwidth $\hat{h}$ and stratum weights $\hat{w}_j$ are data-driven.

Developing valid inference under estimated bandwidths and weights presents three coupled difficulties.
Substituting random $(\hat{h},\hat{w})$ into stratified U-statistics introduces a parameter-estimation effect \citep{randles1982asymptotic} whose order depends on the fairness regime: under unfairness ($\theta(h_0)>0$), the U-statistics are non-degenerate at rate $n^{-1/2}$, whereas under exact conditional fairness ($\theta(h_0)=0$), they become degenerate at rate $n^{-1}$ \citep{serfling1980approximation,gretton2012kernel}.
Treating $\hat{h}$ as fixed inside standard variance formulas therefore distorts confidence intervals and boundary test sizes.
In addition, the median heuristic admits a U-quantile Bahadur expansion \citep{arcones1996bahadur,garreau2018large} whose influence function depends on the unknown pairwise-distance density $f_R(h_0)$, which must be estimated consistently at the random point $\hat{h}_{\mathrm{med}}$.
Finally, regulatory auditing involves two distinct testing problems: exact fairness testing ($H_0:\Delta_{2,\nu}(h_0)=0$) cannot rely on normal approximations because of U-statistic degeneracy, whereas approximate fairness testing ($H_0:\Delta_{2,\nu}(h_0)\le\varepsilon$ versus certification $H_0:\Delta_{2,\nu}(h_0)\ge\varepsilon$ for $\varepsilon>0$) suffers from non-invariance and Delta-method singularity in root-scale Wald statistics when $\hat{\theta}_{\mathrm{ad}}$ approaches zero \citep{gregory1985formulating,vandervaart1998asymptotic}.

\begin{figure}[tbp]
  \centering
  \includegraphics[width=0.96\textwidth]{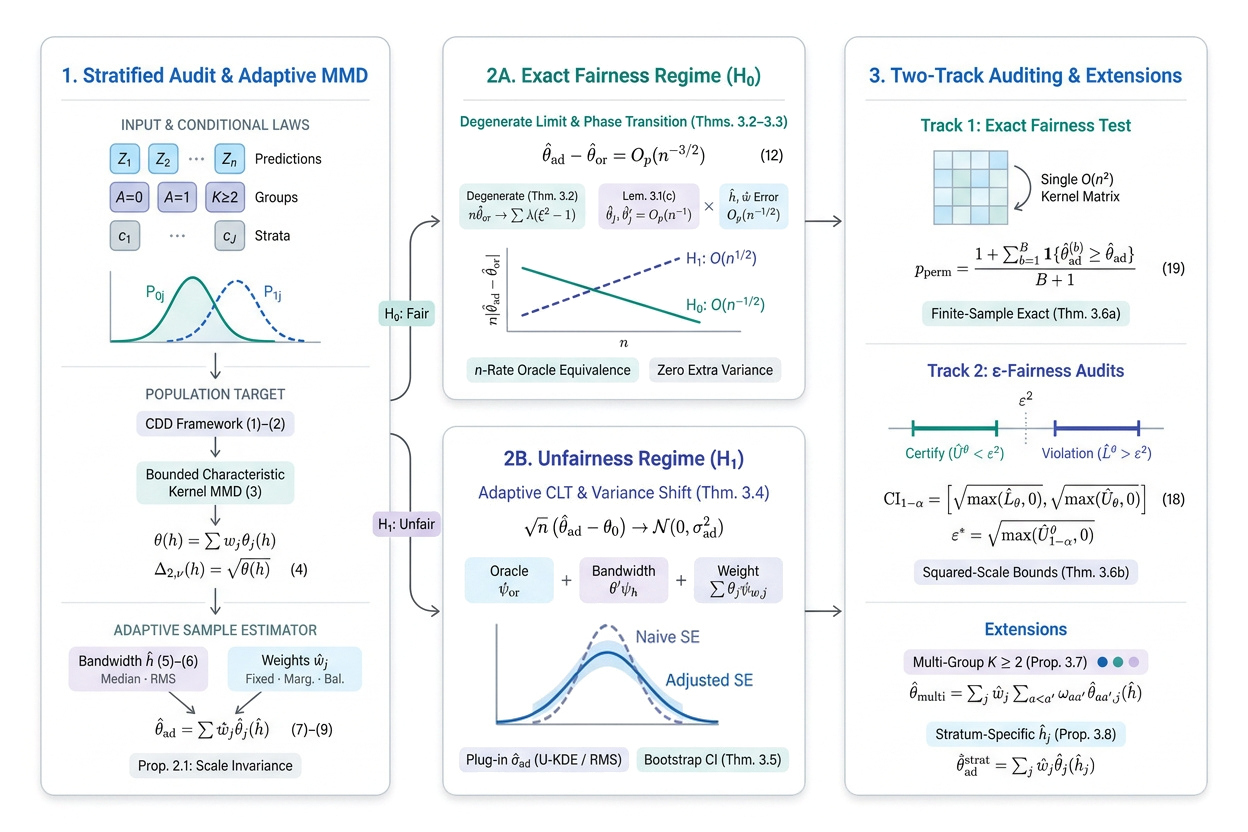}
  \caption{Overview of the two-regime statistical inference framework for adaptive-bandwidth conditional MMD fairness auditing. \textbf{Panel~1}: On stratified inputs $O_i=(Z_i,A_i,C_i)$, the conditional distributional disparity framework~\eqref{eq:delta-lq}--\eqref{eq:delta-linf} is instantiated with a bounded characteristic kernel MMD~\eqref{eq:mmd-def} to define the quadratic population target~\eqref{eq:main-targets}; combining a scale-equivariant bandwidth $\hat{h}$~\eqref{eq:h-med}--\eqref{eq:h-rms} with stratum weights $\hat{w}_j$ yields the unit-invariant estimator $\hat{\theta}_{\mathrm{ad}}$~\eqref{eq:strat-u-main}--\eqref{eq:est-root} (Proposition~\ref{prop:invariance}). \textbf{Panel~2A}: Under exact fairness ($H_0:\theta(h_0)=0$), bandwidth and weight errors decay at $O_p(n^{-3/2})$ (Theorems~\ref{thm:oracle-h0}--\ref{thm:dichotomy}). This $n$-rate oracle equivalence underpins \textbf{Track~1}, a finite-sample exact single-kernel-matrix permutation test $p_{\mathrm{perm}}$~\eqref{eq:perm-pval-main} (Theorem~\ref{thm:tests}(a)). \textbf{Panel~2B}: Under unfairness ($H_1:\theta(h_0)>0$), bandwidth and weight influence functions shift the limiting variance $\sigma_{\mathrm{ad}}^2$ (Theorem~\ref{thm:ad-clt}). Consistent plug-in standard errors and tuning-free bootstrap intervals (Theorem~\ref{thm:var-boot}) power \textbf{Track~2} squared-scale intervals~\eqref{eq:root-ci-main} and $\varepsilon$-fairness certification/violation tests (Theorem~\ref{thm:tests}(b)), alongside multi-group ($\hat{\theta}_{\mathrm{multi}}$) and stratum-specific bandwidth ($\hat{\theta}_{\mathrm{ad}}^{\mathrm{strat}}$) extensions (Propositions~\ref{prop:multigroup}--\ref{prop:strat-bw}).}
  \label{fig:framework}
\end{figure}

We address these challenges within the two-regime auditing framework summarized in Figure~\ref{fig:framework}.
In Section~\ref{sec:method}, we instantiate $\CDD_{\ell_2}$ with scale-family characteristic kernels, show that any shift-invariant, scale-equivariant bandwidth rule gives exact location--scale invariance (Proposition~\ref{prop:invariance}), explain why binary decisions cause Gaussian MMD collapse and zero median bandwidth (Proposition~\ref{prop:binary}), and unify fixed, empirical marginal, and group-balanced stratum weights.
Accounting for random cell counts, Section~\ref{sec:theory} establishes Oracle benchmarks under $H_1$ and $H_0$ (Theorems~\ref{thm:oracle-h1}--\ref{thm:oracle-h0}) and proves a sharp adaptive-to-oracle phase transition (Theorem~\ref{thm:dichotomy}): bandwidth and weight estimation errors enter at $O_p(n^{-1/2})$ under $H_1$ but collapse to $O_p(n^{-3/2})$ under $H_0$.

Building on this dichotomy, we develop a complete inference and auditing toolkit in Sections~\ref{sec:inference}--\ref{sec:extensions}.
Under $H_1$, we derive adaptive asymptotic normality (Theorem~\ref{thm:ad-clt}) and prove consistency of both plug-in standard errors (via pairwise-distance KDE for the median heuristic and a density-free formula for the root-mean-square rule) and tuning-free nonparametric bootstrap intervals (Theorem~\ref{thm:var-boot}).
Under $H_0$, permutation invariance of symmetric bandwidths and empirical weights produces a finite-sample exact, single-kernel-matrix within-stratum permutation test, paired with monotonically transformed squared-scale bounds for $\varepsilon$-fairness violation and certification tests (Theorem~\ref{thm:tests}).
We further extend all results to multi-group protected attributes and stratum-specific bandwidths (Propositions~\ref{prop:multigroup}--\ref{prop:strat-bw}).
In Section~\ref{sec:experiments}, three Monte Carlo studies and held-out audits on Law School, ACS Folktables, Adult, and COMPAS show that naive CIs suffer severe under-coverage, conservative over-coverage, and substantial boundary size distortion, whereas Adjusted Plug-in and Bootstrap procedures restore nominal accuracy and uncover pronounced distributional disparities even after conditional means are aligned.
Section~\ref{sec:discussion} concludes with practical auditing guidelines and open directions, while all technical proofs appear in the Supplementary Material.

\section{Conditional Group Fairness Measure and MMD Estimators}
\label{sec:method}

\subsection{Conditional Distributional Disparity and Scope of Fairness Criteria}
\label{sec:cdd-scope}

Let $A\in\cA$ denote a protected attribute in a finite group set $\cA$, and let $Z\in\R^d$ ($d\ge 1$) denote the audited output (risk score, predicted probability vector, regression prediction, or representation).
Let $C\in\cC_*$ be a conditioning variable defining the comparable evaluation domain $\cC_*$, and write $\Pcond{a}{c}:=\cL(Z\mid A=a,C=c)$ for the conditional distribution of $Z$ given $(A=a,C=c)$.
We fix a reference probability measure $\nu$ on $\cC_*$ satisfying $\nu\ll P_{C\mid A=a}$ for all $a\in\cA$, ensuring that conditional distributions are comparable $\nu$-almost everywhere.

Following the $\ell_p$-aggregated conditional demographic disparity ($\CDD_{\ell_p}$) framework of \citet[Definition~4]{ghassemi2025auditing}, we unify notation across fairness tasks by writing, for any measurable distributional divergence $D(\cdot,\cdot)\ge 0$ and aggregation order $q\in[1,\infty]$,
\begin{align}
  \Delta_{q,\nu}
  &:= \left[\int_{\cC_*} \left\{\sup_{\substack{a,a'\in\cA\\a\ne a'}} D\big(\Pcond{a}{c},\Pcond{a'}{c}\big)\right\}^q \diff\nu(c)\right]^{1/q},
  \qquad 1\le q<\infty,
  \label{eq:delta-lq}\\
  \Delta_{\infty,\nu}
  &:= \esssup_{c\sim\nu}\sup_{\substack{a,a'\in\cA\\a\ne a'}} D\big(\Pcond{a}{c},\Pcond{a'}{c}\big).
  \label{eq:delta-linf}
\end{align}
When $\cA=\{0,1\}$, $Z=f(X)$, $C=L$, and $\nu=\mathbb{Q}(L)$, equation~\eqref{eq:delta-lq} coincides with $\CDD_{\ell_q}(f)$ in \citet{ghassemi2025auditing}.
By monotonicity of $L_q(\nu)$ norms on probability spaces, $\Delta_{q_1,\nu}\le\Delta_{q_2,\nu}\le\Delta_{\infty,\nu}$ for $1\le q_1\le q_2<\infty$, with $\lim_{q\to\infty}\Delta_{q,\nu}=\Delta_{\infty,\nu}$.
Whenever $D$ characterizes distributions ($D(P,Q)=0\iff P=Q$), $\Delta_{q,\nu}=0$ holds if and only if $\Pcond{a}{c}=\Pcond{a'}{c}$ for all $a,a'\in\cA$ and $\nu$-almost every $c\in\cC_*$.
This condition corresponds to conditional independence $Z\perp A\mid C$ on $\supp(\nu)$.
Given a tolerance $\varepsilon\ge 0$, the inequality $\Delta_{q,\nu}\le\varepsilon$ defines an $\varepsilon$-approximate conditional fairness constraint.

\begin{remark}[Essential Versus Pointwise Worst-Case Constraints]
If an application requires the disparity bound to hold at every point $c\in\cC_*$ rather than $\nu$-almost everywhere, one obtains the pointwise supremum $\Delta:=\sup_{a\ne a',\,c\in\cC_*}D(\Pcond{a}{c},\Pcond{a'}{c})\ge\Delta_{\infty,\nu}$. Equality $\Delta_{\infty,\nu}=\Delta$ holds whenever $\cC_*$ is finite discrete with strictly positive weights $\nu(\{c_j\})>0$, or when $c\mapsto\sup_{a\ne a'}D(\Pcond{a}{c},\Pcond{a'}{c})$ is continuous and $\supp(\nu)=\cC_*$.
\end{remark}

Table~\ref{tab:fairness-mapping} maps major conditional group-fairness criteria into~\eqref{eq:delta-lq}--\eqref{eq:delta-linf} for continuous or multivariate predictive outputs $Z\in\R^d$. Individual fairness \citep{dwork2012fairness} and counterfactual fairness require similarity metrics or causal graphs and lie outside the present statistical scope.

\begin{table}[t]
\centering
\caption{Instantiations of the conditional distributional disparity framework~\eqref{eq:delta-lq} for continuous or multivariate predictive outputs ($S=f(X)\in\R^d$ denotes continuous scores, regression outputs, or predicted probabilities; $Y$ denotes the target outcome; $L$ denotes legitimate covariates).}
\label{tab:fairness-mapping}
\small
\begin{tabularx}{\textwidth}{@{}p{3.8cm}p{3.4cm}X@{}}
\toprule
Fairness Criterion & Audited $(Z, C)$ & Statistical Meaning of $\Delta_{q,\nu}=0$ \\
\midrule
Demographic Parity (DP) & $Z=S$, $C\equiv\text{const.}$ & $S\perp A$; unconditional distribution equality across groups ($J=1$). \\
Conditional Demographic Parity (CDP) & $Z=S$, $C=L$ & $S\perp A\mid L$; identical output distributions within each legitimate stratum. \\
Equalized Odds (EO) & $Z=S$, $C=Y$ & $S\perp A\mid Y$; identical score distributions conditional on true outcome class/stratum. \\
Equal Opportunity & $Z=S$, $C=Y$, $\nu=\delta_1$ & Equal score distributions within the positive outcome stratum $Y=1$. \\
Discretized Sufficiency & $Z=Y\in\R^d$, $C=\text{bin}(S)$ & $Y\perp A\mid \text{bin}(S)$; equal conditional outcome distributions within score tiers (distinct from group-wise probability calibration). \\
\bottomrule
\end{tabularx}
\end{table}

\subsection{Distribution Distance Selection, MMD Instantiation, and Scale Invariance}
\label{sec:mmd-choice}

Selecting $D$ balances metric sensitivity, moment requirements, dimension scaling, and statistical tractability.
Total variation distance is difficult to estimate for continuous $Z\in\R^d$ without nonparametric density estimation.
Wasserstein distance, adopted by \citet{ghassemi2025auditing} for fair regularization, provides clear optimal-transport geometry.
However, its empirical estimator converges at rate $O(n^{-1/d})$ for $d\ge 3$ \citep{fournier2015rate}, and Sinkhorn approximations introduce entropic bias.
By contrast, Maximum Mean Discrepancy \citep{sriperumbudur2010hilbert,gretton2012kernel} embeds distributions into a reproducing kernel Hilbert space (RKHS) $\cH_h$ associated with a positive-definite kernel $k_h:\R^d\times\R^d\to\R$:
\begin{equation}
  \MMD_h^2(P,Q) = \|\mu_{P,h}-\mu_{Q,h}\|_{\cH_h}^2
  = \E[k_h(X,X')] + \E[k_h(V,V')] - 2\E[k_h(X,V)],
  \label{eq:mmd-def}
\end{equation}
where $X,X'\stackrel{\mathrm{i.i.d.}}{\sim}P$ and $V,V'\stackrel{\mathrm{i.i.d.}}{\sim}Q$ are independent.
When $k_h$ in~\eqref{eq:mmd-def} is bounded and characteristic, such as the Gaussian kernel $k_h(z,z')=\exp(-\|z-z'\|^2/(2h^2))$ ($h>0$), $\MMD_h(P,Q)=0$ holds if and only if $P=Q$.
Such kernels require no moment conditions on $Z$, and their unbiased U-estimators converge at the dimension-free rate $O_p(n^{-1/2})$.

For our main statistical theory, we fix a binary protected attribute $\cA=\{0,1\}$, finite discrete strata $\cC_*=\{c_1,\dots,c_J\}$ ($J\ge 1$) with positive weights $w_j=\nu(\{c_j\})>0$ ($\sum_{j=1}^J w_j=1$), and quadratic aggregation $q=2$.
Extensions to multi-group attributes ($\cA=\{1,\dots,K\}$) and stratum-specific bandwidths are developed in Section~\ref{sec:extensions}.
Writing $P_{aj}:=\Pcond{a}{c_j}$, the population targets are
\begin{equation}
  \theta_j(h) := \MMD_h^2(P_{0j},P_{1j}),\qquad
  \theta(h) := \sum_{j=1}^J w_j\theta_j(h),\qquad
  \Delta_{2,\nu}(h) := \sqrt{\theta(h)}.
  \label{eq:main-targets}
\end{equation}
When $J=1$, $\Delta_{2,\nu}(h)$ in~\eqref{eq:main-targets} reduces to standard unconditional two-sample MMD. Choosing $q=2$ makes $\Delta_{2,\nu}^2(h)=\theta(h)$ a smooth linear combination of stratum squared MMDs, enabling exact U-statistic inference.

A common concern about data-driven kernel bandwidths is that the population value $h_0=T(H)$ depends on the marginal output distribution $H=\cL(Z)$.
The next proposition shows that pairing a scale-family kernel with a scale-equivariant bandwidth functional makes $\Delta_{q,\nu}(h_0)$ strictly unit-invariant.

\begin{proposition}[Location--Scale Invariance]
\label{prop:invariance}
Suppose $k_h(z,z')=\kappa(\|z-z'\|/h)$ is a scale-family kernel and the bandwidth functional $T$ is shift-invariant and scale-equivariant, i.e., $T(\cL(\alpha Z+b))=|\alpha|\,T(\cL(Z))$ for all $b\in\R^d$ and $\alpha\neq 0$. Let $\tilde{Z}=\alpha Z+b$ with marginal law $\tilde{H}$, conditional laws $\tilde{P}_{aj}$, and bandwidth $\tilde{h}_0=T(\tilde{H})>0$. Then $\MMD_{\tilde{h}_0}(\tilde{P}_{0j},\tilde{P}_{1j})=\MMD_{h_0}(P_{0j},P_{1j})$ for every $j=1,\dots,J$, and hence $\Delta_{q,\nu}(\tilde{h}_0)=\Delta_{q,\nu}(h_0)$ for every $q\in[1,\infty]$. Both the pairwise-distance median heuristic and the root-mean-square pairwise distance satisfy this property.
\end{proposition}

Proposition~\ref{prop:invariance} resolves a fundamental limitation of fixed-bandwidth kernel metrics: under any fixed $h$, rescaling output units (such as changing monetary units or standardizing risk scores) alters the argument $\|Z-Z'\|/h$ and can arbitrarily inflate or attenuate $\Delta_{q,\nu}(h)$, whereas a scale-equivariant bandwidth keeps the population disparity strictly dimensionless.
Equally important, the next proposition clarifies the proper output domain for median-heuristic MMD auditing by examining binary decisions.

\begin{proposition}[Binary Output Degeneracy]
\label{prop:binary}
Let $Z\in\{0,1\}$ be binary with pooled prevalence $p=\Prob(Z=1)$ and conditional laws $P_{0j}=\mathrm{Bern}(p_{0j}^*)$, $P_{1j}=\mathrm{Bern}(p_{1j}^*)$. Then:
\begin{enumerate}[label=(\alph*),leftmargin=1.8em]
  \item For the Gaussian kernel with any $h>0$, $\MMD_h^2(P_{0j},P_{1j})=2(1-e^{-1/(2h^2)})(p_{0j}^*-p_{1j}^*)^2$, reducing MMD to a scalar multiple of $|p_{0j}^*-p_{1j}^*|$.
  \item For independent $Z,Z'\sim H=\mathrm{Bern}(p)$, $\Prob(\|Z-Z'\|=0)=p^2+(1-p)^2=\frac{1}{2}+2(p-\frac{1}{2})^2\ge\frac{1}{2}$, so the population median pairwise distance satisfies $h_0=F_R^{-1}(1/2)\equiv 0$.
\end{enumerate}
\end{proposition}

For binary decisions, Gaussian MMD therefore adds no distributional information beyond selection-rate differences, and the median heuristic degenerates identically to zero.
By contrast, for continuous scores, regression predictions, and multivariate representations, MMD captures full distributional discrepancies while median and RMS bandwidths stay strictly positive and scale-invariant.
For discrete ordinal instruments (such as the 10-level COMPAS decile score in Section~\ref{sec:real-data}), the density-free RMS rule provides a valid alternative when the distance distribution is atomic.

\subsection{Sampling Scheme, Data-Driven Bandwidth and Weights, and Estimators}
\label{sec:estimators}

We observe an i.i.d.\ evaluation sample $O_i=(Z_i,A_i,C_i)\sim P$, $i=1,\dots,n$, drawn independently of any training data used to fit the predictive model.
All statistical inference therefore targets the fixed deployed model.
Write $I_{aj,i}:=\ind(A_i=a,C_i=c_j)$, $I_{\cdot j,i}:=\ind(C_i=c_j)$, and $I_{a\cdot,i}:=\ind(A_i=a)$, with random cell counts $n_{aj}:=\sum_{i=1}^n I_{aj,i}$, $n_{\cdot j}:=n_{0j}+n_{1j}$, and $n_a:=\sum_{j=1}^J n_{aj}$.
Define the empirical proportions $\hat{p}_{aj}:=n_{aj}/n$, $\hat{p}_{\cdot j}:=n_{\cdot j}/n$, $\hat{p}_{a\cdot}:=n_a/n$, and $\hat{q}_{aj}:=n_{aj}/n_a$, and let $\mathcal{E}_n:=\{\min_{a,j}n_{aj}\ge 2\}$ denote the non-degeneracy event.

Let $\hat{h}=T(\hat{H}_n)$ be a data-driven bandwidth estimator targeting the fixed rule value $h_0=T(H)>0$. Here, ``Oracle'' refers to knowing the rule's population bandwidth $h_0$ and population weights $w$, not to knowing a test-power-optimal bandwidth \citep[cf.][]{schrab2023mmd}. We develop our theory for general asymptotically linear rules $T$ and specialize to two canonical choices. The first is the pairwise-distance median heuristic \citep{garreau2018large}: letting $R=\|Z-Z'\|$ ($Z,Z'\stackrel{\mathrm{i.i.d.}}{\sim}H$) with CDF $F_R$,
\begin{equation}
  h_{0,\mathrm{med}} = F_R^{-1}(1/2),\qquad
  \hat{h}_{\mathrm{med}} = \median\{\|Z_i-Z_\ell\|: 1\le i<\ell\le n\}.
  \label{eq:h-med}
\end{equation}
The second is the root-mean-square (RMS) pairwise distance,
\begin{equation}
  h_{0,\mathrm{rms}} = \big(\E\|Z-Z'\|^2\big)^{1/2} = \sqrt{2\operatorname{tr}(\Cov(Z))},\qquad
  \hat{h}_{\mathrm{rms}} = \left[\binom{n}{2}^{-1}\sum_{1\le i<\ell\le n}\|Z_i-Z_\ell\|^2\right]^{1/2}.
  \label{eq:h-rms}
\end{equation}
For the reference measure $\nu$, we unify the three weighting schemes highlighted by \citet[Section~4.2]{ghassemi2025auditing}: fixed policy or uniform weights ($\hat{w}_j\equiv w_j$), empirical marginal weights $\hat{w}_j=n_{\cdot j}/n$ targeting $w_j=p_{\cdot j}:=\Prob(C=c_j)$, and group-balanced weights $\hat{w}_j=\frac{1}{2}(n_{0j}/n_0+n_{1j}/n_1)$ targeting $w_j=\frac{1}{2}(q_{0j}+q_{1j})$, where $q_{aj}:=p_{aj}/p_{a\cdot}=\Prob(C=c_j\mid A=a)$.

On $\mathcal{E}_n$, the stratum unbiased two-sample U-estimator for fixed $h>0$ is
\begin{equation}
  \hat{\theta}_j(h) := U_{00,j}(h) + U_{11,j}(h) - 2U_{01,j}(h),
  \label{eq:strat-u-main}
\end{equation}
where {\thinmuskip=1mu\thickmuskip=1.5mu\medmuskip=2mu $U_{aa,j}(h):=\frac{1}{n_{aj}(n_{aj}-1)}\sum_{i\ne\ell}I_{aj,i}I_{aj,\ell}k_h(Z_i,Z_\ell)$ and $U_{01,j}(h):=\frac{1}{n_{0j}n_{1j}}\sum_{i\ne\ell}I_{0j,i}I_{1j,\ell}k_h(Z_i,Z_\ell)$} (setting $\hat{\theta}_j(h):=0$ on $\mathcal{E}_n^c$). The Oracle and Adaptive estimators on the squared and root scales are then
\begin{align}
  \hat{\theta}_{\mathrm{or}} &:= \sum_{j=1}^J w_j\hat{\theta}_j(h_0), &
  \hat{\theta}_{\mathrm{ad}} &:= \sum_{j=1}^J \hat{w}_j\hat{\theta}_j(\hat{h}),
  \label{eq:est-sq}\\
  \hat{\Delta}_{\mathrm{or}} &:= \sqrt{\max\{\hat{\theta}_{\mathrm{or}},0\}}, &
  \hat{\Delta}_{\mathrm{ad}} &:= \sqrt{\max\{\hat{\theta}_{\mathrm{ad}},0\}}.
  \label{eq:est-root}
\end{align}
While $\hat{\theta}_{\mathrm{or}}$ in~\eqref{eq:est-sq} is conditionally unbiased given $\mathcal{E}_n$, plugging in data-driven $\hat{h}$ from~\eqref{eq:h-med}--\eqref{eq:h-rms} and empirical weights $\hat{w}_j$ removes finite-sample unbiasedness.
Because unbiased U-estimators can take negative values near zero, truncation in~\eqref{eq:est-root} is applied only when reporting root-scale estimates.
All asymptotic expansions and squared-scale confidence bounds operate directly on the untruncated statistic $\hat{\theta}_{\mathrm{ad}}$.

\section{Asymptotic Theory and Statistical Inference}
\label{sec:theory}

We state our regularity assumptions upfront. Write $\dot{k}_h:=\partial_h k_h$, $\ddot{k}_h:=\partial_h^2 k_h$, $\dddot{k}_h:=\partial_h^3 k_h$, $\theta_j'(h):=\partial_h\theta_j(h)$, $\theta'(h):=\sum_{j=1}^J w_j\theta_j'(h)$, and let $\hat{\theta}_j'(h)$ and $\hat{\theta}_j''(h)$ denote~\eqref{eq:strat-u-main} evaluated with $\dot{k}_h$ and $\ddot{k}_h$. Complete proofs of all results appear in the Supplementary Material.

\begin{assumption}[Sampling and Overlap]\label{assump:A1}
Observations $O_1,\dots,O_n$ are i.i.d.\ from a fixed evaluation law $P$, $J\ge 1$ is fixed and finite, and $p_{\min}:=\min_{a\in\{0,1\},\,1\le j\le J}p_{aj}>0$.
\end{assumption}

\begin{assumption}[Smooth Bounded Scale-Family Characteristic Kernel]\label{assump:A2}
The kernel $k_h(z,z')=\kappa(\|z-z'\|/h)$ is symmetric, continuous, and characteristic on $\R^d$ for every $h>0$. On a compact interval $\mathcal{U}_0=[h_0-\delta_0,h_0+\delta_0]\subset(0,\infty)$ ($0<\delta_0<h_0$), $h\mapsto k_h(z,z')$ is three times continuously differentiable with uniform bounds $\sup_{z,z'\in\R^d,\,h\in\mathcal{U}_0}|\partial_h^m k_h(z,z')|\le M_m<\infty$ for $m\in\{0,1,2,3\}$.
\end{assumption}

For the Gaussian kernel, letting $u=\|z-z'\|^2/h^2$, we have $\dot{k}_h=(u/h)e^{-u/2}$, $\ddot{k}_h=((u^2-3u)/h^2)e^{-u/2}$, and $\dddot{k}_h=((u^3-9u^2+12u)/h^3)e^{-u/2}$, all uniformly bounded on $\R^d\times\R^d\times\mathcal{U}_0$ without any moment conditions on $Z$.

\begin{assumption}[Asymptotically Linear Bandwidth]\label{assump:A3}
The bandwidth rule satisfies $h_0=T(H)>0$ and $\hat{h}-h_0=n^{-1}\sum_{i=1}^n\psi_h(O_i)+o_p(n^{-1/2})$, where $\psi_h$ depends only on $Z$, $\E[\psi_h(O)]=0$, and $\E[\psi_h(O)^2]<\infty$. Specifically:
\begin{enumerate}[label=(\alph*),leftmargin=1.8em]
  \item For $\hat{h}_{\mathrm{med}}$: $h_0=F_R^{-1}(1/2)>0$ is unique and $F_R$ is continuously differentiable near $h_0$ with density $f_R(h_0)>0$.
  \item For $\hat{h}_{\mathrm{rms}}$: $\E\|Z\|^4<\infty$ and $\operatorname{tr}(\Cov(Z))>0$.
\end{enumerate}
\end{assumption}

\begin{assumption}[Asymptotically Linear Stratum Weights]\label{assump:A4}
The reference weights satisfy $w_j>0$ ($\sum_{j=1}^J w_j=1$) and $\hat{w}_j-w_j=n^{-1}\sum_{i=1}^n\psi_{w,j}(O_i)+o_p(n^{-1/2})$ with $\E[\psi_{w,j}(O)]=0$ and $\E[\psi_{w,j}(O)^2]<\infty$. For the three canonical rules:
\begin{enumerate}[label=(\roman*),leftmargin=1.8em]
  \item \emph{Fixed / uniform}: $\psi_{w,j}(O_i)\equiv 0$;
  \item \emph{Empirical marginal}: $\psi_{w,j}^{\mathrm{marg}}(O_i)=I_{\cdot j,i}-p_{\cdot j}$;
  \item \emph{Group-balanced}: $\psi_{w,j}^{\mathrm{bal}}(O_i)=\frac{1}{2p_{0\cdot}}(I_{0j,i}-q_{0j}I_{0\cdot,i})+\frac{1}{2p_{1\cdot}}(I_{1j,i}-q_{1j}I_{1\cdot,i})$.
\end{enumerate}
\end{assumption}

\begin{assumption}[Non-Degenerate First-Order Variance under $H_1$]\label{assump:A5}
Whenever $\theta(h_0)>0$, the limiting variances $\sigma_{\mathrm{or}}^2:=\Var(\psi_{\mathrm{or}}(O))$ and $\sigma_{\mathrm{ad}}^2:=\Var(\psi_{\mathrm{ad}}(O))$ defined in Theorems~\ref{thm:oracle-h1} and~\ref{thm:ad-clt} satisfy $\sigma_{\mathrm{or}}^2>0$ and $\sigma_{\mathrm{ad}}^2>0$.
\end{assumption}

\begin{remark}[Necessity of Explicit Variance Positivity]
Strict positivity $\theta(h_0)>0$ does not automatically guarantee $\sigma_{\mathrm{or}}^2>0$ or $\sigma_{\mathrm{ad}}^2>0$ (for example, point-mass conditional laws $P_{0j}=\delta_0, P_{1j}=\delta_1$ have $\theta_j(h_0)>0$ with zero variance, and $\psi_{\mathrm{or}}$ could theoretically cancel linearly with $\theta'(h_0)\psi_h$). Assumption~\ref{assump:A5} rules out such degenerate boundary cases.
\end{remark}

\subsection{Oracle Estimator Benchmarks}
\label{sec:oracle}

For $h>0$ and stratum $j$, let $\mu_{aj}(z;h):=\E[k_h(z,Z')\mid A'=a,C'=c_j]$, let $\eta_j(z;h):=\mu_{0j}(z;h)-\mu_{1j}(z;h)$ denote the stratum RKHS witness function, and define the centered witness functions $\tilde{\eta}_{0j}(z;h):=\eta_j(z;h)-\E_{P_{0j}}[\eta_j(Z;h)]$ and $\tilde{\eta}_{1j}(z;h):=-(\eta_j(z;h)-\E_{P_{1j}}[\eta_j(Z;h)])$. Define the Oracle influence functions
\begin{equation}
  \psi_{\mathrm{or},j}(O_i;h) := \frac{2I_{0j,i}}{p_{0j}}\,\tilde{\eta}_{0j}(Z_i;h) + \frac{2I_{1j,i}}{p_{1j}}\,\tilde{\eta}_{1j}(Z_i;h),
  \qquad
  \psi_{\mathrm{or}}(O_i) := \sum_{j=1}^J w_j\psi_{\mathrm{or},j}(O_i;h_0).
  \label{eq:psi-or-main}
\end{equation}

\begin{theorem}[Oracle Asymptotic Normality under $H_1$]
\label{thm:oracle-h1}
Under Assumptions~\ref{assump:A1}, \ref{assump:A2}, and~\ref{assump:A5} with $\theta(h_0)>0$:
\begin{align*}
  \sqrt{n}\big(\hat{\theta}_{\mathrm{or}}-\theta(h_0)\big)
  &= \frac{1}{\sqrt{n}}\sum_{i=1}^n\psi_{\mathrm{or}}(O_i) + O_p(n^{-1/2})
  \convD \mathcal{N}(0,\sigma_{\mathrm{or}}^2),\\
  \sqrt{n}\big(\hat{\Delta}_{\mathrm{or}}-\Delta_{2,\nu}(h_0)\big)
  &\convD \mathcal{N}\!\left(0,\frac{\sigma_{\mathrm{or}}^2}{4\theta(h_0)}\right),
\end{align*}
where the disjointness of cells $(a,j)$ in~\eqref{eq:psi-or-main} gives
\[
  \sigma_{\mathrm{or}}^2 = \Var(\psi_{\mathrm{or}}(O))
  = 4\sum_{j=1}^J w_j^2\left(\frac{\Var_{P_{0j}}(\eta_j(Z;h_0))}{p_{0j}}+\frac{\Var_{P_{1j}}(\eta_j(Z;h_0))}{p_{1j}}\right) > 0.
\]
\end{theorem}

Note that under i.i.d.\ sampling, random fluctuations in the cell counts $n_{aj}$ contribute only $O_p(n^{-1})$ to $\hat{\theta}_{\mathrm{or}}-\theta(h_0)$ because $\hat{\theta}_j(h_0)$ is conditionally unbiased given $(n_{0j},n_{1j})$. Under exact fairness, however, the first-order witness function vanishes identically ($\eta_j\equiv 0$) and $\hat{\theta}_{\mathrm{or}}$ becomes a degenerate U-statistic.

\begin{theorem}[Oracle Degenerate Limit under $H_0$]
\label{thm:oracle-h0}
Suppose Assumptions~\ref{assump:A1}--\ref{assump:A2} hold and exact conditional fairness $H_0:P_{0j}=P_{1j}=:P_j$ holds for every $j=1,\dots,J$. Let $\{\lambda_{j,m}\}_{m=1}^\infty$ ($\sum_{m=1}^\infty\lambda_{j,m}<\infty$) be the eigenvalues of the $P_j$-centered kernel integral operator $\tilde{k}_{j,h_0}$ on $L^2(P_j)$. Then
\[
  n\,\hat{\theta}_{\mathrm{or}} \convD \sum_{j=1}^J w_j\!\left(\frac{1}{p_{0j}}+\frac{1}{p_{1j}}\right)\sum_{m=1}^\infty\lambda_{j,m}(\xi_{j,m}^2-1),
\]
where $\{\xi_{j,m}:1\le j\le J,\;m\ge 1\}$ are mutually independent $\mathcal{N}(0,1)$ random variables.
\end{theorem}

When $J=1$ and $p_{01}=p_{11}=1/2$ ($m=n/2$), Theorem~\ref{thm:oracle-h0} recovers $m\,\hat{\theta}_{\mathrm{or}}\convD 2\sum_m\lambda_m(\xi_m^2-1)$ \citep[Theorem~12]{gretton2012kernel}.

\subsection{Adaptive-to-Oracle Discrepancy: A Regime-Dependent Dichotomy}
\label{sec:dichotomy}

We next characterize the difference $\hat{\theta}_{\mathrm{ad}}-\hat{\theta}_{\mathrm{or}}$ induced by replacing $(h_0,w)$ with $(\hat{h},\hat{w})$. First, uniform boundedness of derivatives in Assumption~\ref{assump:A2} provides sharp Lipschitz and degeneracy control on $\mathcal{U}_0$.

\begin{lemma}[Bandwidth Smoothness and Remainder Control]
\label{lem:remainder-main}
Under Assumptions~\ref{assump:A1}--\ref{assump:A2}, for every $j\in\{1,\dots,J\}$: (a) deterministically on $\mathcal{E}_n$, $|\hat{\theta}_j^{(m)}(h_1)-\hat{\theta}_j^{(m)}(h_2)|\le 4M_{m+1}|h_1-h_2|$ and $\sup_{h\in\mathcal{U}_0}|\hat{\theta}_j^{(m)}(h)|\le 4M_m$ for $m\in\{0,1,2\}$; (b) under general $P$, $\hat{\theta}_j'(h_0)-\theta_j'(h_0)=O_p(n^{-1/2})$; (c) under $H_0:P_{0j}=P_{1j}$, $\theta_j^{(m)}(h)\equiv 0$ on $\mathcal{U}_0$ and $\hat{\theta}_j^{(m)}(h_0)=O_p(n^{-1})$ for $m\in\{0,1,2\}$.
\end{lemma}

\begin{theorem}[Adaptive-to-Oracle Phase Transition]
\label{thm:dichotomy}
Suppose Assumptions~\ref{assump:A1}--\ref{assump:A4} hold.
\begin{enumerate}[label=(\alph*),leftmargin=1.8em]
  \item \emph{Non-null regime ($\theta(h_0)>0$):}
  \begin{equation}
    \hat{\theta}_{\mathrm{ad}}-\hat{\theta}_{\mathrm{or}}
    = \theta'(h_0)(\hat{h}-h_0) + \sum_{j=1}^J\theta_j(h_0)(\hat{w}_j-w_j) + O_p(n^{-1}).
    \label{eq:gap-h1-main}
  \end{equation}
  Hence $\sqrt{n}(\hat{\theta}_{\mathrm{ad}}-\hat{\theta}_{\mathrm{or}})=O_p(1)$: the adaptive and Oracle estimators are \emph{not} asymptotically equivalent at rate $n^{-1/2}$ whenever $\theta'(h_0)\psi_h+\sum_j\theta_j(h_0)\psi_{w,j}\not\equiv 0$.
  \item \emph{Exact conditional fairness regime ($H_0:P_{0j}=P_{1j}$ for all $j=1,\dots,J$):}
  \begin{equation}
    \hat{\theta}_{\mathrm{ad}}-\hat{\theta}_{\mathrm{or}} = O_p(n^{-3/2}),
    \qquad\text{so}\qquad
    n\big(\hat{\theta}_{\mathrm{ad}}-\hat{\theta}_{\mathrm{or}}\big) = O_p(n^{-1/2}) = o_p(1).
    \label{eq:gap-h0-main}
  \end{equation}
  Thus $n\,\hat{\theta}_{\mathrm{ad}}$ shares the exact limiting distribution of $n\,\hat{\theta}_{\mathrm{or}}$ in Theorem~\ref{thm:oracle-h0} (first-order oracle equivalence).
\end{enumerate}
\end{theorem}

Theorem~\ref{thm:dichotomy} establishes a sharp dichotomy between~\eqref{eq:gap-h1-main} and~\eqref{eq:gap-h0-main}.
Under $H_0$, $\theta_j(h)\equiv 0$ for all $h>0$, so both the derivative $\theta'(h_0)$ and stratum disparities $\theta_j(h_0)$ vanish identically.
Combined with the degeneracy of $\hat{\theta}_j'(h_0)$ and $\hat{\theta}_j''(h_0)$ (Lemma~\ref{lem:remainder-main}(c)), bandwidth and weight errors drop to $O_p(n^{-3/2})$.
This remainder is negligible even at the accelerated $n$-rate of degenerate U-statistics.
Under $H_1$, by contrast, both estimation errors enter directly at the primary $n^{-1/2}$ scale.

\subsection{Adaptive Asymptotic Normality, Variance Estimation, Bootstrap, and Auditing Tests}
\label{sec:inference}

To make Theorem~\ref{thm:dichotomy} operational, we first record the explicit bandwidth influence functions for our two canonical rules \citep{arcones1996bahadur,garreau2018large}.

\begin{lemma}[Explicit Bandwidth Influence Functions]
\label{lem:bw-if-main}
Under Assumption~\ref{assump:A3}(a), $\hat{h}_{\mathrm{med}}$ satisfies Assumption~\ref{assump:A3} with influence function
\begin{equation}
  \psi_{h,\mathrm{med}}(O_i) = -\frac{2}{f_R(h_0)}\Big(\Prob_{Z'\sim H}\big(\|Z_i-Z'\|\le h_0\mid Z_i\big)-\frac{1}{2}\Big).
  \label{eq:bw-al-main}
\end{equation}
Under Assumption~\ref{assump:A3}(b), $\hat{h}_{\mathrm{rms}}$ satisfies Assumption~\ref{assump:A3} (with $O_p(n^{-1})$ remainder) and $\psi_{h,\mathrm{rms}}(O_i)=(2\|Z_i-\E[Z]\|^2-h_{0,\mathrm{rms}}^2)/(2h_{0,\mathrm{rms}})$.
\end{lemma}

Combining Theorems~\ref{thm:oracle-h1} and~\ref{thm:dichotomy}(a) with Lemma~\ref{lem:bw-if-main} gives the limiting distribution of the adaptive estimator. Define the total adaptive influence function
\begin{equation}
  \psi_{\mathrm{ad}}(O_i) := \psi_{\mathrm{or}}(O_i) + \theta'(h_0)\psi_h(O_i) + \sum_{j=1}^J\theta_j(h_0)\psi_{w,j}(O_i).
  \label{eq:psi-ad-main}
\end{equation}

\begin{theorem}[Asymptotic Normality of the Adaptive Estimator]
\label{thm:ad-clt}
Under Assumptions~\ref{assump:A1}--\ref{assump:A5} with $\theta(h_0)>0$,
\[
  \sqrt{n}\big(\hat{\theta}_{\mathrm{ad}}-\theta(h_0)\big) \convD \mathcal{N}(0,\sigma_{\mathrm{ad}}^2),
  \qquad
  \sqrt{n}\big(\hat{\Delta}_{\mathrm{ad}}-\Delta_{2,\nu}(h_0)\big) \convD \mathcal{N}\!\left(0,\frac{\sigma_{\mathrm{ad}}^2}{4\theta(h_0)}\right),
\]
where $\sigma_{\mathrm{ad}}^2:=\Var(\psi_{\mathrm{ad}}(O))>0$ for $\psi_{\mathrm{ad}}$ in~\eqref{eq:psi-ad-main}. Moreover, because $\E[\psi_{\mathrm{or}}(O)\mid A,C]=0$ while $\psi_{w,j}(O)$ depends only on $(A,C)$, $\psi_{\mathrm{or}}$ and $\psi_{w,j}$ are orthogonal, giving
\begin{equation}
  \sigma_{\mathrm{ad}}^2
  = \sigma_{\mathrm{or}}^2
  + \Var\!\left(\theta'(h_0)\psi_h(O)+\sum_{j=1}^J\theta_j(h_0)\psi_{w,j}(O)\right)
  + 2\theta'(h_0)\Cov\big(\psi_{\mathrm{or}}(O),\psi_h(O)\big).
  \label{eq:var-decomp}
\end{equation}
\end{theorem}

Equation~\eqref{eq:var-decomp} explains both directions of naive confidence-interval failure.
Weight estimation alone (which is orthogonal to $\psi_{\mathrm{or}}$) and the quadratic bandwidth term $\theta'(h_0)^2\Var(\psi_h)$ strictly increase $\sigma_{\mathrm{ad}}^2$ above $\sigma_{\mathrm{or}}^2$, causing naive fixed-bandwidth CIs to \emph{under-cover}.
Conversely, a strongly negative cross-covariance $2\theta'(h_0)\Cov(\psi_{\mathrm{or}},\psi_h)$ can push $\sigma_{\mathrm{ad}}^2$ below $\sigma_{\mathrm{or}}^2$.
In that regime, naive CIs \emph{over-cover} conservatively with inflated widths and reduced power in boundary tests.

For variance estimation, construct the empirical influence function
\begin{equation}
  \hat{\psi}_{\mathrm{ad}}(O_i) := \hat{\psi}_{\mathrm{or}}(O_i) + \hat{\theta}'(\hat{h})\hat{\psi}_h(O_i) + \sum_{j=1}^J\hat{\theta}_j(\hat{h})\hat{\psi}_{w,j}(O_i),
  \qquad
  \hat{\sigma}_{\mathrm{ad}}^2 := \frac{1}{n}\sum_{i=1}^n\big(\hat{\psi}_{\mathrm{ad}}(O_i)-\bar{\hat{\psi}}_{\mathrm{ad}}\big)^2,
  \label{eq:plugin-var-main}
\end{equation}
where the empirical Oracle component replaces~\eqref{eq:psi-or-main} with leave-one-out conditional kernel means and centered witness differences on $\mathcal{E}_n$,
\begin{align*}
  \hat{\mu}_{aj}^{(-i)}(Z_i;\hat{h}) &:= \frac{1}{n_{aj}-I_{aj,i}}\sum_{\ell\ne i} I_{aj,\ell}\,k_{\hat{h}}(Z_i,Z_\ell),
  \qquad
  \hat{\eta}_j^{(-i)}(Z_i;\hat{h}) := \hat{\mu}_{0j}^{(-i)}(Z_i;\hat{h})-\hat{\mu}_{1j}^{(-i)}(Z_i;\hat{h}),\\
  \hat{\psi}_{\mathrm{or}}(O_i) &:= \sum_{j=1}^J \hat{w}_j\!\left[\frac{2I_{0j,i}}{\hat{p}_{0j}}\big(\hat{\eta}_j^{(-i)}(Z_i;\hat{h})-\bar{\hat{\eta}}_{0j}\big)-\frac{2I_{1j,i}}{\hat{p}_{1j}}\big(\hat{\eta}_j^{(-i)}(Z_i;\hat{h})-\bar{\hat{\eta}}_{1j}\big)\right],
\end{align*}
with cell averages $\bar{\hat{\eta}}_{0j}=U_{00,j}(\hat{h})-U_{01,j}(\hat{h})$ and $\bar{\hat{\eta}}_{1j}=U_{01,j}(\hat{h})-U_{11,j}(\hat{h})$. The remaining terms set $\hat{\psi}_{w,j}$ by substituting empirical proportions $(\hat{p}_{\cdot j},\hat{p}_{a\cdot},\hat{q}_{aj})$ into Assumption~\ref{assump:A4}, $\hat{\psi}_{h,\mathrm{rms}}(O_i)=(2\|Z_i-\bar{Z}\|^2-\hat{h}_{\mathrm{rms}}^2)/(2\hat{h}_{\mathrm{rms}})$, and estimate~\eqref{eq:bw-al-main} via
\[
  \hat{\psi}_{h,\mathrm{med}}(O_i) := -\frac{2}{\hat{f}_R(\hat{h}_{\mathrm{med}})}\left(\frac{1}{n-1}\sum_{\ell\ne i}\ind\big(\|Z_i-Z_\ell\|\le\hat{h}_{\mathrm{med}}\big)-\frac{1}{2}\right),
\]
using the U-statistic pairwise-distance kernel density estimator
\begin{equation}
  \hat{f}_R(t) := \frac{1}{\binom{n}{2}b_n}\sum_{1\le i<\ell\le n} K\!\left(\frac{\|Z_i-Z_\ell\|-t}{b_n}\right),
  \label{eq:u-kde-main}
\end{equation}
with a symmetric $C^2$ density kernel $K$ having bounded $K,K',K''$ and $\int|K'(u)|\diff u<\infty$ (compactly supported, or Gaussian under globally bounded $f_R$).
Because $\hat{h}_{\mathrm{med}}$ is random, controlling the second-order Taylor remainder $\hat{f}_R''(\tilde{h})(\hat{h}_{\mathrm{med}}-h_0)^2$ requires $n b_n^3\to\infty$.
This condition holds for $b_n\asymp n^{-1/5}$ scaled by the sample size $n$ rather than by the pair count $\binom{n}{2}$.

To avoid selecting the auxiliary density bandwidth $b_n$ altogether, we also analyze standard nonparametric bootstrap resampling $O_1^*,\dots,O_n^*\stackrel{\mathrm{i.i.d.}}{\sim}\Prob_n$, producing $\hat{\theta}_{\mathrm{ad}}^*$ and $\hat{\Delta}_{\mathrm{ad}}^*$ (with conditional law $\Prob^*$ given $O_1,\dots,O_n$).

\begin{theorem}[Consistent Plug-in Variance and Bootstrap Consistency]
\label{thm:var-boot}
Under Assumptions~\ref{assump:A1}--\ref{assump:A5} with $\theta(h_0)>0$:
\begin{enumerate}[label=(\alph*),leftmargin=1.8em]
  \item \emph{Plug-in consistency:} For $\hat{h}_{\mathrm{rms}}$, $\hat{\sigma}_{\mathrm{ad}}^2\convP\sigma_{\mathrm{ad}}^2$ with no auxiliary tuning parameter. For $\hat{h}_{\mathrm{med}}$, if $b_n\to 0$ and $n b_n^3\to\infty$, then $\hat{f}_R(\hat{h}_{\mathrm{med}})\convP f_R(h_0)$ and $\hat{\sigma}_{\mathrm{ad}}^2\convP\sigma_{\mathrm{ad}}^2$.
  \item \emph{Bootstrap consistency:} For both $\hat{h}_{\mathrm{med}}$ and $\hat{h}_{\mathrm{rms}}$ and all three weight rules in Assumption~\ref{assump:A4},
  \begin{align*}
    \sup_{x\in\R}\left|\Prob^*\!\big(\sqrt{n}(\hat{\theta}_{\mathrm{ad}}^*-\hat{\theta}_{\mathrm{ad}})\le x\big) - \Prob\big(\sqrt{n}(\hat{\theta}_{\mathrm{ad}}-\theta(h_0))\le x\big)\right| &\convP 0,\\
    \sup_{x\in\R}\left|\Prob^*\!\big(\sqrt{n}(\hat{\Delta}_{\mathrm{ad}}^*-\hat{\Delta}_{\mathrm{ad}})\le x\big) - \Prob\big(\sqrt{n}(\hat{\Delta}_{\mathrm{ad}}-\Delta_{2,\nu}(h_0))\le x\big)\right| &\convP 0.
  \end{align*}
\end{enumerate}
\end{theorem}

The proof of Theorem~\ref{thm:var-boot}(b) combines U-process bootstrap theory \citep{arcones1992bootstrap,arcones1993limit} with Hadamard differentiability of the median functional \citep{vandervaart1996weak}.
Diagonal bootstrap ties ($O_i^*=O_\ell^*$) induce only an $O_p(n^{-1})$ V-to-U discrepancy, which vanishes under $\sqrt{n}$-scaling.

\paragraph{Numerically Stable Confidence Intervals and Two-Track Auditing Tests.}
To avoid dividing by $\sqrt{\hat{\theta}_{\mathrm{ad}}}$ near zero, we construct the $(1-\alpha)$ confidence interval $[\hat{L}_\theta,\hat{U}_\theta]$ on the squared scale (via $\hat{\theta}_{\mathrm{ad}}\pm z_{1-\alpha/2}\hat{\sigma}_{\mathrm{ad}}/\sqrt{n}$ or bootstrap quantiles) and transform monotonically to the root scale:
\begin{equation}
  \mathrm{CI}_{1-\alpha}\big(\Delta_{2,\nu}(h_0)\big) := \left[\sqrt{\max\{\hat{L}_\theta,0\}},\;\sqrt{\max\{\hat{U}_\theta,0\}}\right].
  \label{eq:root-ci-main}
\end{equation}
For hypothesis testing, we separate exact fairness detection from approximate fairness auditing into two tracks.
Under Track~1, which tests exact conditional fairness ($H_0:\Delta_{2,\nu}(h_0)=0$ versus $H_1:\Delta_{2,\nu}(h_0)>0$), let $\mathcal{G}_{\mathrm{strat}}$ be the group of all permutations $\pi$ of $\{1,\dots,n\}$ preserving strata ($C_{\pi(i)}=C_i$ for all $i$), and write $O^\pi:=\{(Z_i,A_{\pi(i)},C_i)\}_{i=1}^n$. Drawing $\pi_1,\dots,\pi_B\stackrel{\mathrm{i.i.d.}}{\sim}\mathrm{Unif}(\mathcal{G}_{\mathrm{strat}})$, we compute the permutation $p$-value \citep{phipson2010permutation}
\begin{equation}
  p_{\mathrm{perm}} := \frac{1+\sum_{b=1}^B\ind\big(\hat{\theta}_{\mathrm{ad}}(O^{\pi_b})\ge\hat{\theta}_{\mathrm{ad}}(O)\big)}{B+1}.
  \label{eq:perm-pval-main}
\end{equation}
Under Track~2, which conducts $\varepsilon$-approximate fairness audits for any pre-specified tolerance $\varepsilon>0$, we form division-free one-sided squared-scale bounds $\hat{L}_{1-\alpha}^\theta:=\hat{\theta}_{\mathrm{ad}}-z_{1-\alpha}\hat{\sigma}_{\mathrm{ad}}/\sqrt{n}$ and $\hat{U}_{1-\alpha}^\theta:=\hat{\theta}_{\mathrm{ad}}+z_{1-\alpha}\hat{\sigma}_{\mathrm{ad}}/\sqrt{n}$ (or their bootstrap counterparts). We reject $H_0^{\mathrm{viol}}:\Delta_{2,\nu}(h_0)\le\varepsilon$ (flagging a violation) if $\hat{L}_{1-\alpha}^\theta>\varepsilon^2$, and reject $H_0^{\mathrm{cert}}:\Delta_{2,\nu}(h_0)\ge\varepsilon$ (certifying $\varepsilon$-fairness) if $\hat{U}_{1-\alpha}^\theta<\varepsilon^2$. Equivalently, $\varepsilon^*:=\sqrt{\max\{\hat{U}_{1-\alpha}^\theta,0\}}$ reports the smallest tolerance level certified at confidence level $1-\alpha$.

\begin{theorem}[Validity of Two-Track Fairness Auditing Tests]
\label{thm:tests}
Suppose Assumptions~\ref{assump:A1}--\ref{assump:A4} hold, $\hat{h}=T(\hat{H}_n)$ is symmetric in $\{Z_1,\dots,Z_n\}$, and $\hat{w}$ follows any rule in Assumption~\ref{assump:A4}.
\begin{enumerate}[label=(\alph*),leftmargin=1.8em]
  \item \emph{Exactness and oracle equivalence of $p_{\mathrm{perm}}$ in~\eqref{eq:perm-pval-main}:} For every $\pi\in\mathcal{G}_{\mathrm{strat}}$, $\hat{h}(O^\pi)=\hat{h}(O)$ and $\hat{w}_j(O^\pi)=\hat{w}_j(O)$ identically. Hence under $H_0:P_{0j}=P_{1j}\;(\forall j)$, $\Prob_{H_0}(p_{\mathrm{perm}}\le\alpha)\le\alpha$ holds \emph{exactly} for every finite $n\ge 1$ and $B\ge 1$; the kernel matrix $K_{\hat{h}}$ is computed only once across all $B$ permutations; and as $n,B\to\infty$, the permutation critical value converges in probability to the $(1-\alpha)$-quantile of the Oracle null law in Theorem~\ref{thm:oracle-h0}. Under any fixed alternative $\theta(h_0)>0$, $\Prob_{H_1}(p_{\mathrm{perm}}\le\alpha)\to 1$.
  \item \emph{Asymptotic validity of $\varepsilon$-fairness tests:} For any $\varepsilon>0$ with Assumption~\ref{assump:A5} holding on the boundary $\Delta_{2,\nu}(h_0)=\varepsilon$, using consistent plug-in $\hat{\sigma}_{\mathrm{ad}}$ or bootstrap quantiles yields asymptotic size $\alpha$ on the boundary $\Delta_{2,\nu}(h_0)=\varepsilon$ and power converging to $1$ in the strict interiors (including certification power converging to $1$ at exact fairness $\theta(h_0)=0$).
\end{enumerate}
\end{theorem}

The invariance of $\hat{h}$ and $\hat{w}_j$ under within-stratum permutations provides both finite-sample exactness and substantial computational savings.
Algorithm~\ref{alg:audit} summarizes the complete point-estimation and two-track auditing workflow; all $B_{\mathrm{perm}}$ permuted statistics evaluate via a single BLAS matrix multiplication per stratum on the precomputed zero-diagonal kernel matrix (detailed with an execution flowchart in Section~S4 and Figure~S1 of the Supplementary Material).

\begin{algorithm}[htbp]
\caption{Two-Track Adaptive-Bandwidth Conditional MMD Fairness Audit}
\label{alg:audit}
\small\linespread{1.05}\selectfont
\begin{algorithmic}[1]
\Require Evaluation sample $\{O_i=(Z_i,A_i,C_i)\}_{i=1}^n$; bandwidth rule $T\in\{\text{median},\text{rms}\}$; weight mode (fixed, marginal, or balanced); significance level $\alpha\in(0,1)$; tolerance $\varepsilon>0$; permutation count $B_{\mathrm{perm}}$; inference mode (plug-in or bootstrap with $B_{\mathrm{boot}}$ resamples).
\Ensure Point estimate $\hat{\Delta}_{\mathrm{ad}}$; $(1-\alpha)$ CI; exact $p$-value $p_{\mathrm{perm}}$; certified bound $\varepsilon^*$; decision $\hat{d}_{\alpha,\varepsilon}$.
\vspace{2.5pt}
\State $\hat{h} \gets T(\hat{H}_n)$ via~\eqref{eq:h-med} or~\eqref{eq:h-rms}; compute stratum weights $\hat{w}_1,\dots,\hat{w}_J$.
\For{$j=1,\dots,J$}
  \State $\tilde{K}^{(j)} \gets \big[k_{\hat{h}}(Z_i,Z_\ell)\ind(i\ne\ell)\big]_{C_i=C_\ell=c_j}$.
  \State Compute $\hat{\theta}_j(\hat{h})$ via~\eqref{eq:strat-u-main} and $\hat{\theta}_j'(\hat{h})$.
\EndFor
\State $\hat{\theta}_{\mathrm{ad}} \gets \sum_{j=1}^J \hat{w}_j\hat{\theta}_j(\hat{h})$; \quad $\hat{\Delta}_{\mathrm{ad}} \gets \sqrt{\max\{\hat{\theta}_{\mathrm{ad}},0\}}$.
\For{$b=1,\dots,B_{\mathrm{perm}}$} \Comment{Track~1}
  \State Sample $\pi_b\sim\mathrm{Unif}(\mathcal{G}_{\mathrm{strat}})$; \quad $\hat{\theta}_{\mathrm{ad}}^{(b)} \gets \hat{\theta}_{\mathrm{ad}}(O^{\pi_b})$ reusing $\{\tilde{K}^{(j)}\}_{j=1}^J$ and $\hat{w}$.
\EndFor
\State $p_{\mathrm{perm}} \gets (B_{\mathrm{perm}}+1)^{-1}\big(1+\sum_{b=1}^{B_{\mathrm{perm}}}\ind(\hat{\theta}_{\mathrm{ad}}^{(b)}\ge\hat{\theta}_{\mathrm{ad}})\big)$.
\If{inference mode $=$ plug-in} \Comment{Track~2}
  \State Compute $\hat{\psi}_{\mathrm{ad}}(O_i)$ and $\hat{\sigma}_{\mathrm{ad}}^2$ via~\eqref{eq:plugin-var-main}--\eqref{eq:u-kde-main}; \quad $\widehat{\mathrm{SE}} \gets \hat{\sigma}_{\mathrm{ad}}/\sqrt{n}$.
\Else
  \For{$b=1,\dots,B_{\mathrm{boot}}$}
    \State Draw $O^{*(b)}\stackrel{\mathrm{i.i.d.}}{\sim}\Prob_n$; compute $\hat{h}^{*(b)}$, $\hat{w}^{*(b)}$, and $\hat{\theta}_{\mathrm{ad}}^{*(b)}$.
  \EndFor
  \State $\widehat{\mathrm{SE}} \gets \mathrm{sd}\big(\{\hat{\theta}_{\mathrm{ad}}^{*(b)}\}_{b=1}^{B_{\mathrm{boot}}}\big)$.
\EndIf
\State $[\hat{L}_\theta,\hat{U}_\theta] \gets \hat{\theta}_{\mathrm{ad}}\pm z_{1-\alpha/2}\widehat{\mathrm{SE}}$; \quad $(\hat{L}_{1-\alpha}^\theta,\hat{U}_{1-\alpha}^\theta) \gets \hat{\theta}_{\mathrm{ad}}\mp z_{1-\alpha}\widehat{\mathrm{SE}}$.
\State $\mathrm{CI}_{1-\alpha} \gets \big[\sqrt{\max\{\hat{L}_\theta,0\}},\;\sqrt{\max\{\hat{U}_\theta,0\}}\big]$; \quad $\varepsilon^* \gets \sqrt{\max\{\hat{U}_{1-\alpha}^\theta,0\}}$.
\If{$\hat{L}_{1-\alpha}^\theta > \varepsilon^2$}
  \State $\hat{d}_{\alpha,\varepsilon} \gets \text{violation}$.
\ElsIf{$\hat{U}_{1-\alpha}^\theta < \varepsilon^2$}
  \State $\hat{d}_{\alpha,\varepsilon} \gets \text{certified}$.
\Else
  \State $\hat{d}_{\alpha,\varepsilon} \gets \text{inconclusive}$.
\EndIf
\State \Return $(\hat{\Delta}_{\mathrm{ad}},\, \mathrm{CI}_{1-\alpha},\, p_{\mathrm{perm}},\, \varepsilon^*,\, \hat{d}_{\alpha,\varepsilon})$.
\end{algorithmic}
\end{algorithm}

\subsection{Methodological Extensions}
\label{sec:extensions}

We extend this theory in two directions relevant to applied auditing: multi-group protected attributes and heteroscedastic conditioning strata.

\begin{proposition}[Multi-Group Pairwise Aggregation]
\label{prop:multigroup}
Let $\cA=\{1,\dots,K\}$ with fixed $K\ge 2$ and $\min_{a\in\cA,\,1\le j\le J}p_{aj}>0$. For fixed pair weights $\omega_{aa'}>0$ ($1\le a<a'\le K$, $\sum_{a<a'}\omega_{aa'}=1$), define
\[
  \theta_{\mathrm{multi}}(h) := \sum_{j=1}^J w_j\sum_{1\le a<a'\le K}\omega_{aa'}\MMD_h^2(P_{aj},P_{a'j}),
  \qquad
  \hat{\theta}_{\mathrm{multi}} := \sum_{j=1}^J \hat{w}_j\sum_{1\le a<a'\le K}\omega_{aa'}\hat{\theta}_{aa',j}(\hat{h}).
\]
Under Assumptions~\ref{assump:A1}--\ref{assump:A5}: (a) when $\theta_{\mathrm{multi}}(h_0)>0$, $\sqrt{n}(\hat{\theta}_{\mathrm{multi}}-\theta_{\mathrm{multi}}(h_0))\convD\mathcal{N}(0,\sigma_{\mathrm{multi}}^2)$ with observation-level influence function summing $\omega_{aa'}\psi_{\mathrm{or},aa',j}$ (automatically capturing all cross-pair covariances among pairs sharing a group $a$), and both plug-in variance and bootstrap consistency hold; (b) under $H_0:P_{1j}=\dots=P_{Kj}\;(\forall j)$, $n(\hat{\theta}_{\mathrm{multi}}-\hat{\theta}_{\mathrm{multi,or}})=O_p(n^{-1/2})=o_p(1)$ and the within-stratum permutation test remains finite-sample exact.
\end{proposition}

\begin{proposition}[Stratum-Specific Data-Driven Bandwidths]
\label{prop:strat-bw}
Let $\hat{h}_j:=T(\hat{H}_{n,j})$ be estimated from $\{Z_i:C_i=c_j\}$ targeting $h_{0j}:=T(H_j)>0$, with within-stratum linear expansion $\hat{h}_j-h_{0j}=n_{\cdot j}^{-1}\sum_{i:C_i=c_j}\psi_{h,j}(O_i)+o_p(n^{-1/2})$. Define $\theta^{\mathrm{strat}}(\mathbf{h}_0):=\sum_{j=1}^J w_j\theta_j(h_{0j})$ and $\hat{\theta}_{\mathrm{ad}}^{\mathrm{strat}}:=\sum_{j=1}^J\hat{w}_j\hat{\theta}_j(\hat{h}_j)$. Then: (a) under $H_1$ with positive variance $\sigma_{\mathrm{strat}}^2>0$, $\sqrt{n}(\hat{\theta}_{\mathrm{ad}}^{\mathrm{strat}}-\theta^{\mathrm{strat}}(\mathbf{h}_0))\convD\mathcal{N}(0,\sigma_{\mathrm{strat}}^2)$ with total influence function
\[
  \psi_{\mathrm{ad}}^{\mathrm{strat}}(O_i) = \sum_{j=1}^J w_j\psi_{\mathrm{or},j}(O_i;h_{0j})
  + \sum_{j=1}^J w_j\theta_j'(h_{0j})\frac{I_{\cdot j,i}}{p_{\cdot j}}\psi_{h,j}(O_i)
  + \sum_{j=1}^J\theta_j(h_{0j})\psi_{w,j}(O_i),
\]
and both plug-in variance and bootstrap remain consistent; (b) under $H_0$, $n(\hat{\theta}_{\mathrm{ad}}^{\mathrm{strat}}-\hat{\theta}_{\mathrm{or}}^{\mathrm{strat}})=O_p(n^{-1/2})=o_p(1)$, and because every stratum multiset $\{Z_i:C_i=c_j\}$ is preserved under $\pi\in\mathcal{G}_{\mathrm{strat}}$, $\hat{h}_j(O^\pi)=\hat{h}_j(O)$ for all $j$, preserving exact finite-sample permutation validity.
\end{proposition}

\section{Simulation Studies and Real-Data Applications}
\label{sec:experiments}

\subsection{Monte Carlo Simulation Studies}
\label{sec:sim}

We evaluated finite-sample performance across three simulation studies designed to test every theoretical prediction in Section~\ref{sec:theory}.
All Gaussian population targets $\theta_j(h_0)$ were computed via the exact Gaussian convolution identity.
We calibrated $h_{0,\mathrm{med}}$ from $8\times 10^6$ independent pairs and evaluated $h_{0,\mathrm{rms}}$ analytically.
For the median-heuristic Adjusted Plug-in variance~\eqref{eq:plugin-var-main}--\eqref{eq:u-kde-main}, we used a Gaussian KDE kernel with Silverman-type bandwidth $b_n=1.06\min(\hat{\sigma}_R,\mathrm{IQR}_R/1.349)\,n^{-1/5}$, which satisfies $b_n\to 0$ and $nb_n^3\to\infty$.
All 95\% confidence intervals used the monotonic root transformation~\eqref{eq:root-ci-main}.

\subsubsection*{Study 1: Non-Null Estimation, Naive CI Failure, and Coverage Accuracy}

Study~1 isolates the distinct non-null variance mechanisms predicted by Theorem~\ref{thm:ad-clt} across three two-stratum Gaussian scenarios summarized in Table~\ref{tab:design-s1}.
In Scenario~S1-A, fixed weights eliminate weight-estimation variance while a wide fair second stratum induces large fluctuations in $\hat{h}$, isolating pure bandwidth-driven under-coverage.
In Scenario~S1-B, equal conditional means with contrasting group scales generate strong negative cross-covariance $\Cov(\psi_{\mathrm{or}},\theta'\psi_h)$, pushing $\sigma_{\mathrm{ad}}^2$ below $\sigma_{\mathrm{or}}^2$ and inducing pure bandwidth-driven over-coverage.
Scenario~S1-C combines adaptive bandwidth estimation with empirical marginal weights across one fair and one strongly shifted stratum to test joint variance calibration.

\begin{table}[!htbp]
\centering
\caption{Simulation Study~1 designs ($J=2$, balanced $p_{aj}=0.25$, $n\in\{200,500,1000,2000\}$).}
\label{tab:design-s1}
\footnotesize
\setlength{\tabcolsep}{5pt}
\renewcommand{\arraystretch}{1.22}
\begin{tabularx}{\textwidth}{@{}llll>{\raggedright\arraybackslash}X@{}}
\toprule
Scenario & Stratum~0 ($P_{00}$ vs.\ $P_{10}$) & Stratum~1 ($P_{01}$ vs.\ $P_{11}$) & Weights & Targeted Mechanism \\
\midrule
\textbf{S1-A} & $\mathcal{N}(0,0.3^2)$ vs.\ $\mathcal{N}(1.2,0.3^2)$ & $\mathcal{N}(0,4.0^2)$ (fair, wide) & Fixed & Pure $\hat{h}$ under-coverage \\
\textbf{S1-B} & $\mathcal{N}(0,0.4^2)$ vs.\ $\mathcal{N}(0,2.5^2)$ & $\mathcal{N}(0,0.4^2)$ vs.\ $\mathcal{N}(0,2.5^2)$ & Fixed & Pure $\hat{h}$ over-coverage (eq.\ mean) \\
\textbf{S1-C} & $\mathcal{N}(0,0.5^2)$ (fair) & $\mathcal{N}(0,0.5^2)$ vs.\ $\mathcal{N}(2.2,0.5^2)$ & Marginal & Joint $(\hat{h},\hat{w})$ under-coverage \\
\bottomrule
\end{tabularx}
\par\vspace{3pt}
\begin{minipage}{\textwidth}\footnotesize
\textit{Note:} Fixed weights use $w=(0.5,0.5)$; Marginal weights use $\hat{w}_j=n_{\cdot j}/n$; ``fair'' denotes $P_{0j}=P_{1j}$. Oracle, Naive, and Adjusted Plug-in use $R=1000$ replications; Bootstrap ($B_{\mathrm{boot}}=200$) uses $R=400$ ($n\le 1000$) and $R=240$ ($n=2000$).
\end{minipage}
\end{table}

\begin{figure}[t]
  \centering
  \includegraphics[width=\textwidth]{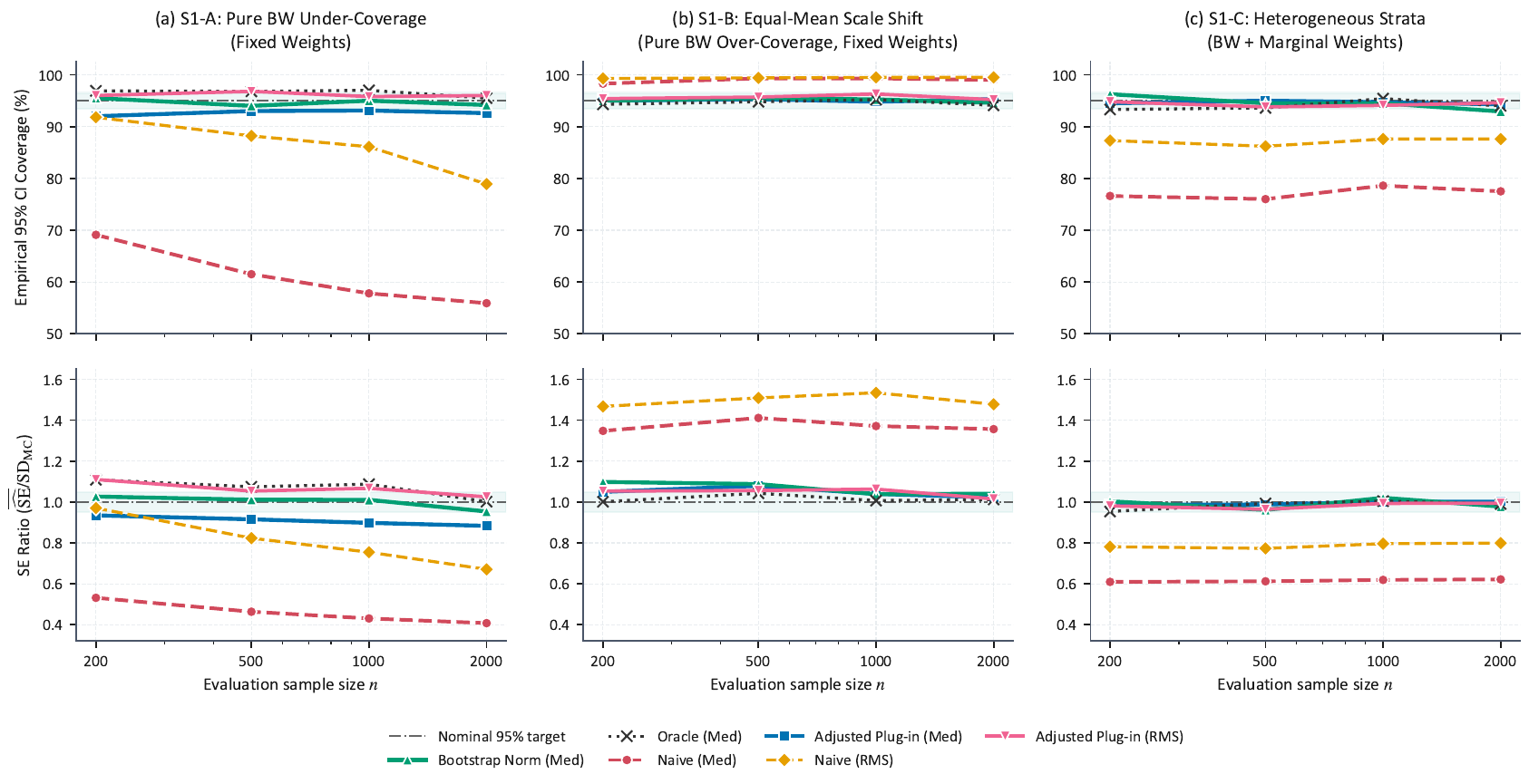}
  \caption{Simulation Study~1: empirical 95\% CI coverage on $\Delta_{2,\nu}(h_0)$ (top) and SE ratio $\overline{\widehat{\mathrm{SE}}}/\mathrm{SD}_{\mathrm{MC}}$ (bottom) across Scenarios S1-A, S1-B, and S1-C. Naive fixed-bandwidth intervals miscalibrated sharply in both directions, whereas Adjusted Plug-in and Bootstrap methods tracked the nominal 95\% target.}
  \label{fig:study1}
\end{figure}

\begin{table}[t]
\centering
\caption{Simulation Study~1: Finite-sample performance of Oracle, Naive, Adjusted Plug-in, and Bootstrap estimators across Scenarios S1-A (pure bandwidth under-coverage), S1-B (equal-mean scale shift, pure bandwidth over-coverage), and S1-C (joint bandwidth and empirical marginal weight under-coverage). Reported are RMSE ($\times 10^2$) on $\Delta_{2,\nu}(h_0)$, SE ratio ($\overline{\widehat{\mathrm{SE}}}/\mathrm{SD}_{\mathrm{MC}}$), and empirical 95\% CI coverage (\%).}
\label{tab:study1}
\small
\setlength{\tabcolsep}{3.5pt}
\resizebox{\textwidth}{!}{%
\begin{tabular}{llrrrrrrrrrrrr}
\toprule
& & \multicolumn{3}{c}{$n=200$} & \multicolumn{3}{c}{$n=500$} & \multicolumn{3}{c}{$n=1000$} & \multicolumn{3}{c}{$n=2000$} \\
\cmidrule(lr){3-5}\cmidrule(lr){6-8}\cmidrule(lr){9-11}\cmidrule(lr){12-14}
Scenario & Method & RMSE & SEr & Cov & RMSE & SEr & Cov & RMSE & SEr & Cov & RMSE & SEr & Cov \\
\midrule
S1-A & Oracle (Med) & 2.18 & 1.11 & 96.9 & 1.23 & 1.07 & 96.8 & 0.81 & 1.09 & 97.0 & 0.60 & 1.00 & 95.5 \\
 & Naive (Med) & 4.52 & 0.53 & 69.1 & 2.83 & 0.46 & 61.5 & 2.04 & 0.43 & 57.8 & 1.47 & 0.41 & 55.9 \\
 & Naive (RMS) & 2.57 & 0.97 & 91.8 & 1.39 & 0.82 & 88.2 & 0.87 & 0.75 & 86.1 & 0.60 & 0.67 & 78.9 \\
 & Adjusted Plug-in (Med) & 4.52 & 0.93 & 92.0 & 2.83 & 0.92 & 93.0 & 2.04 & 0.90 & 93.1 & 1.47 & 0.88 & 92.6 \\
 & Adjusted Plug-in (RMS) & 2.57 & 1.11 & \textbf{96.0} & 1.39 & 1.05 & \textbf{96.8} & 0.87 & 1.07 & \textbf{95.8} & 0.60 & 1.03 & \textbf{96.0} \\
 & Bootstrap Norm (Med) & 4.57 & 1.03 & \textbf{95.5} & 2.88 & 1.01 & 94.0 & 2.03 & 1.01 & \textbf{95.0} & 1.52 & 0.95 & \textbf{94.2} \\
 & Bootstrap Pct (Med) & 4.57 & 1.03 & 92.8 & 2.88 & 1.01 & \textbf{94.2} & 2.03 & 1.01 & 94.0 & 1.52 & 0.95 & 93.8 \\
\midrule
S1-B & Oracle (Med) & 4.32 & 1.00 & 94.3 & 2.60 & 1.04 & 94.8 & 1.89 & 1.01 & 95.2 & 1.33 & 1.01 & 94.1 \\
 & Naive (Med) & 3.26 & 1.35 & 98.3 & 1.93 & 1.41 & 99.3 & 1.39 & 1.37 & 99.3 & 1.00 & 1.36 & 99.0 \\
 & Naive (RMS) & 2.50 & 1.47 & 99.3 & 1.49 & 1.51 & 99.4 & 1.02 & 1.53 & 99.5 & 0.75 & 1.48 & 99.5 \\
 & Adjusted Plug-in (Med) & 3.26 & 1.05 & \textbf{95.0} & 1.93 & 1.08 & \textbf{95.3} & 1.39 & 1.04 & \textbf{94.8} & 1.00 & 1.02 & \textbf{95.3} \\
 & Adjusted Plug-in (RMS) & 2.50 & 1.05 & \textbf{95.4} & 1.49 & 1.06 & \textbf{95.7} & 1.02 & 1.06 & \textbf{96.3} & 0.75 & 1.02 & \textbf{95.2} \\
 & Bootstrap Norm (Med) & 3.25 & 1.10 & \textbf{95.0} & 1.96 & 1.09 & 95.5 & 1.39 & 1.04 & \textbf{95.2} & 0.98 & 1.04 & 94.6 \\
 & Bootstrap Pct (Med) & 3.25 & 1.10 & 95.5 & 1.96 & 1.09 & 94.5 & 1.39 & 1.04 & 95.5 & 0.98 & 1.04 & 94.2 \\
\midrule
S1-C & Oracle (Med) & 2.40 & 0.95 & 93.3 & 1.45 & 0.99 & 93.6 & 1.01 & 1.00 & 95.4 & 0.73 & 0.99 & 94.0 \\
 & Naive (Med) & 3.77 & 0.61 & 76.6 & 2.35 & 0.61 & 76.0 & 1.64 & 0.62 & 78.6 & 1.16 & 0.62 & 77.5 \\
 & Naive (RMS) & 2.96 & 0.78 & 87.3 & 1.89 & 0.77 & 86.2 & 1.30 & 0.80 & 87.6 & 0.92 & 0.80 & 87.6 \\
 & Adjusted Plug-in (Med) & 3.77 & 0.99 & \textbf{94.5} & 2.35 & 0.99 & \textbf{95.0} & 1.64 & 1.00 & \textbf{94.7} & 1.16 & 1.00 & \textbf{94.3} \\
 & Adjusted Plug-in (RMS) & 2.96 & 0.98 & \textbf{94.8} & 1.89 & 0.96 & \textbf{93.8} & 1.30 & 0.99 & \textbf{94.1} & 0.92 & 0.99 & \textbf{94.6} \\
 & Bootstrap Norm (Med) & 3.70 & 1.00 & 96.2 & 2.40 & 0.96 & 94.5 & 1.60 & 1.02 & 94.5 & 1.19 & 0.98 & 92.9 \\
 & Bootstrap Pct (Med) & 3.70 & 1.00 & 95.8 & 2.40 & 0.96 & 94.2 & 1.60 & 1.02 & 94.2 & 1.19 & 0.98 & 92.9 \\
\bottomrule
\end{tabular}%
}
\par\vspace{3pt}
\begin{minipage}{\textwidth}\footnotesize
\textit{Note:} RMSE denotes root-mean-square error ($\times 10^2$) for $\Delta_{2,\nu}(h_0)$; SEr denotes the standard-error ratio $\overline{\widehat{\mathrm{SE}}}/\mathrm{SD}_{\mathrm{MC}}$; Cov denotes empirical 95\% CI coverage (\%). Method labels denote the bandwidth rule (Med: median heuristic $\hat{h}_{\mathrm{med}}$; RMS: root-mean-square rule $\hat{h}_{\mathrm{rms}}$) and bootstrap CI type (Norm: normal approximation; Pct: percentile). Within each scenario, sample size, and bandwidth family (Med or RMS), bold Cov values indicate the feasible method closest to the nominal 95.0\% target (ties both bolded; Oracle excluded).
\end{minipage}
\end{table}

The finite-sample results confirmed both failure directions predicted by Theorem~\ref{thm:ad-clt} (Figure~\ref{fig:study1}, Table~\ref{tab:study1}).
In Scenario~S1-A, ignoring $\hat{h}_{\mathrm{med}}$ randomness missed over half of the true standard error.
The Naive SE ratio declined from $0.53$ ($n=200$) to $0.41$ ($n=2000$), driving Naive 95\% CI coverage down to 55.9\%.
By contrast, Bootstrap normal CIs maintained 94.0\%--95.5\% coverage (SE ratio $0.95$--$1.03$).
The density-free RMS Adjusted Plug-in estimator achieved 95.8\%--96.8\% coverage, whereas Naive RMS coverage dropped to 78.9\%.
Under the median heuristic in S1-A, Adjusted Plug-in improved coverage from 55.9\% to 92.0\%--93.1\% (SE ratio $0.88$--$0.93$).
This mild residual underestimation stemmed from Silverman KDE oversmoothing of the bimodal distance density $f_R$, illustrating the finite-sample robustness of tuning-free Bootstrap inference (Theorem~\ref{thm:var-boot}(b)).
In Scenario~S1-B, negative cross-covariance pushed Naive coverage to 98.3\%--99.3\% (Median) and 99.3\%--99.5\% (RMS), with SE ratios of $1.35$--$1.53$.
Both Adjusted Plug-in and Bootstrap normal methods under the median heuristic restored nominal 94.6\%--95.5\% coverage (SE ratio $1.02$--$1.10$, tightening to $1.02$--$1.04$ for $n\ge 1000$), with comparable calibration for Adjusted Plug-in RMS (95.2\%--96.3\%).
In Scenario~S1-C, empirical weight uncertainty held Naive Median coverage at 76.0\%--78.6\% (SE ratio $0.61$--$0.62$).
Adjusted Plug-in attained unit SE ratios ($0.99$--$1.00$) and 94.3\%--95.0\% coverage across all sample sizes.

\subsubsection*{Study 2: Phase Transition and Two-Track Auditing Tests}

Study~2 evaluated Theorems~\ref{thm:dichotomy} and~\ref{thm:tests} across three complementary experiments summarized in Table~\ref{tab:design-s2}.

\begin{table}[!htbp]
\centering
\caption{Simulation Study~2 designs: adaptive-to-oracle phase transition and two-track auditing tests ($J=2$).}
\label{tab:design-s2}
\footnotesize
\setlength{\tabcolsep}{4pt}
\renewcommand{\arraystretch}{1.15}
\begin{tabularx}{\textwidth}{@{}ll>{\raggedright\arraybackslash}Xll@{}}
\toprule
Task & Goal & Conditional Laws ($P_{0j}$ vs.\ $P_{1j}$) & Weights \& $n$ & $(R, B)$ \\
\midrule
\textbf{S2-A}$^{\dagger}$ &
\begin{tabular}[t]{@{}l@{}}Phase transition\\ (Thm.~\ref{thm:dichotomy})\end{tabular} &
$H_0$: $\mathcal{N}(0,1)$ / $\mathcal{N}(1.5,1.5^2)$ (fair)\newline
$H_1$: $\mathcal{N}(0,0.4^2)$ vs.\ $\mathcal{N}(1.2,0.4^2)$ / $\mathcal{N}(0,3.5^2)$ &
\begin{tabular}[t]{@{}l@{}}Marginal\\ $n=200\text{--}3200$\end{tabular} &
\begin{tabular}[t]{@{}l@{}}$R=400$\\ ($200$ at $3200$)\end{tabular} \\
\addlinespace[4pt]
\textbf{S2-B} &
\begin{tabular}[t]{@{}l@{}}Track~1 perm.\\ (Thm.~\ref{thm:tests}(a))\end{tabular} &
Loc.: $\mathcal{N}(j,1)$ vs.\ $\mathcal{N}(j+\delta,1)$\newline
Scale: $\mathcal{N}(j,1)$ vs.\ $\mathcal{N}(j,(1+\delta)^2)$ &
\begin{tabular}[t]{@{}l@{}}Marginal\\ $n\in\{200,500\}$\end{tabular} &
\begin{tabular}[t]{@{}l@{}}$R=480$\\ $B_{\mathrm{perm}}=399$\end{tabular} \\
\addlinespace[4pt]
\textbf{S2-C} &
\begin{tabular}[t]{@{}l@{}}Track~2 $\varepsilon$-audit\\ (Thm.~\ref{thm:tests}(b))\end{tabular} &
S1-A DGP with $P_{10}=\mathcal{N}(\mu,0.3^2)$\newline
$\mu\in\{0,0.7,1.0,1.2,1.4,1.7\}$, $\varepsilon=0.397$ &
\begin{tabular}[t]{@{}l@{}}Fixed\\ $n\in\{500,1000\}$\end{tabular} &
\begin{tabular}[t]{@{}l@{}}$R=800$ ($320/200$)\\ $B_{\mathrm{boot}}=200$\end{tabular} \\
\bottomrule
\end{tabularx}
\par\vspace{3pt}
\begin{minipage}{\textwidth}\footnotesize
\textit{Note:} In S2-A, strata $(j=0\text{ / }j=1)$ use imbalanced cells $(p_{00},p_{10},p_{01},p_{11})=(0.20,0.30,0.30,0.20)$ and $n\in\{200,400,800,1600,3200\}$ (with fair $j=1$ under $H_1$). S2-B and S2-C use balanced cells $p_{aj}=0.25$; in S2-C, parenthetical $R$ values ($320/200$) denote Bootstrap replications at $n=500/1000$.
\end{minipage}
\end{table}

\begin{figure}[t]
  \centering
  \includegraphics[width=\textwidth]{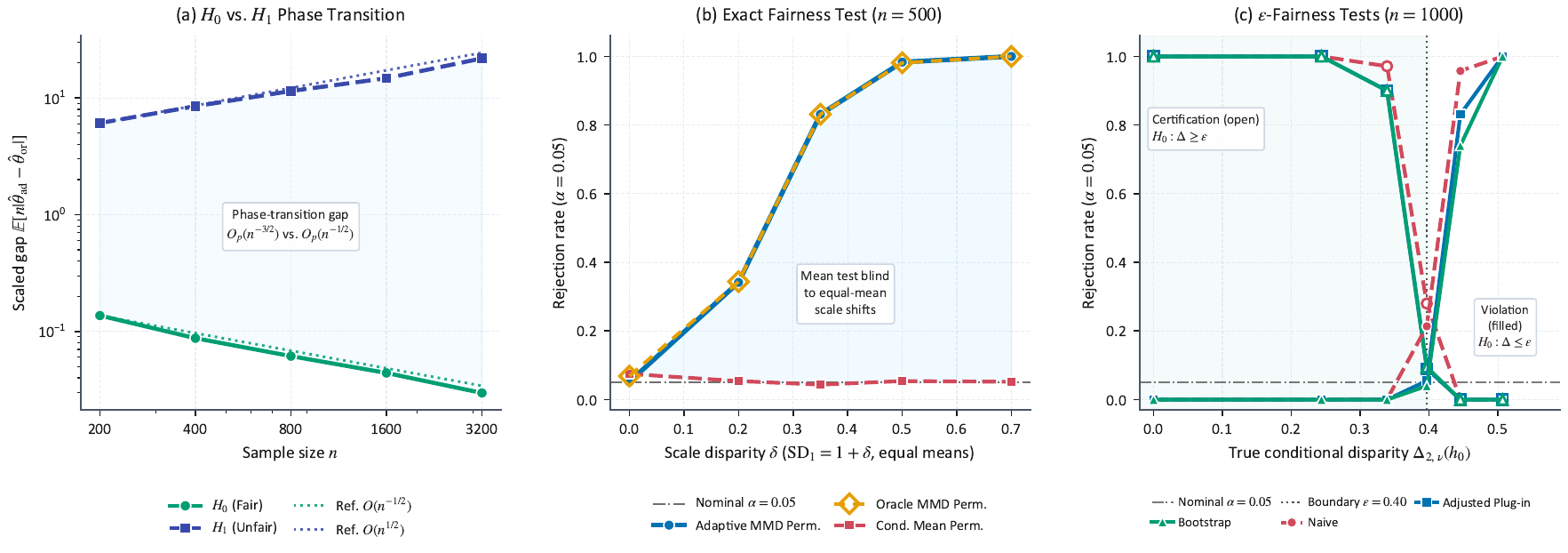}
  \caption{Simulation Study~2: (a) log--log scaling of $\E[n|\hat{\theta}_{\mathrm{ad}}-\hat{\theta}_{\mathrm{or}}|]$ illustrating the $H_0$ versus $H_1$ phase transition (Theorem~\ref{thm:dichotomy}); (b) within-stratum permutation (Perm.) power under equal-mean scale shifts ($n=500$) comparing Track~1 Adaptive MMD ($\hat{h}_{\mathrm{med}},\hat{w}_j$), Oracle MMD ($h_0,w$), and weighted conditional mean-difference (Cond.\ Mean) statistics against nominal $\alpha=0.05$; (c) $\varepsilon$-fairness violation (filled markers) and certification (open markers) rejection curves ($n=1000$) around $\varepsilon=0.397$.}
  \label{fig:study2}
\end{figure}

First, in S2-A we tracked the $n$-scaled adaptive-to-oracle discrepancy $\E[n|\hat{\theta}_{\mathrm{ad}}-\hat{\theta}_{\mathrm{or}}|]$ under exact fairness ($H_0$) versus unfairness ($H_1$).
Under $H_0$, the scaled gap decayed along the theoretical $O(n^{-1/2})$ slope ($0.1367 \to 0.0874 \to 0.0614 \to 0.0440 \to 0.0297$), confirming $|\hat{\theta}_{\mathrm{ad}}-\hat{\theta}_{\mathrm{or}}|=O_p(n^{-3/2})$ (Figure~\ref{fig:study2}(a)), whereas under $H_1$ it grew along $O(n^{1/2})$ from $6.10$ to $21.85$.

Second, in S2-B we compared three within-stratum permutation tests ($B_{\mathrm{perm}}=399$, $\alpha=0.05$) under both location shifts and equal-mean scale shifts: our Track~1 adaptive test (\emph{Adaptive MMD Perm.}, using $\hat{\theta}_{\mathrm{ad}}$ with sample-estimated $\hat{h}_{\mathrm{med}}$ and empirical marginal weights $\hat{w}_j=n_{\cdot j}/n$), an idealized benchmark (\emph{Oracle MMD Perm.}, using $\hat{\theta}_{\mathrm{or}}$ with known population $h_0$ and true weights $w=(0.5,0.5)$), and a first-moment baseline (\emph{Cond.\ Mean Perm.}, applying the same within-stratum permutation scheme to the weighted conditional mean-difference statistic $\hat{\Delta}_{\mathrm{mean}} = (\sum_{j=1}^J \hat{w}_j \|\bar{Z}_{0j}-\bar{Z}_{1j}\|^2)^{1/2}$).
Under $H_0$ ($\delta=0$), empirical sizes remained close to $\alpha=0.05$ ($0.050$--$0.065$).
Under equal-mean scale shifts at $n=500$, the conditional mean test had trivial power near $0.05$ across all $\delta$ (Figure~\ref{fig:study2}(b)).
Meanwhile, adaptive MMD permutation power matched the Oracle curve nearly point for point ($0.342$ vs.\ $0.344$ at $\delta=0.20$; $0.831$ vs.\ $0.831$ at $\delta=0.35$; $0.983$ vs.\ $0.981$ at $\delta=0.50$), confirming Theorem~\ref{thm:tests}(a); location-shift results appear in Table~S2 of the Supplementary Material.

Third, in S2-C we examined Track~2 $\varepsilon$-approximate fairness violation and certification tests around the exact boundary tolerance $\varepsilon=\Delta_{2,\nu}(h_0)\big|_{\mu=1.2}=0.397$.
At the boundary $\Delta_{2,\nu}(h_0)=\varepsilon$ ($n=1000$), Naive testing rejected $H_0^{\mathrm{viol}}$ at rate $0.214$ and falsely certified $H_0^{\mathrm{cert}}$ at rate $0.280$, exceeding $\alpha=0.05$ by more than fourfold (Figure~\ref{fig:study2}(c), Table~\ref{tab:study2_eps}).
By contrast, Adjusted Plug-in controlled violation size at $0.049$ ($n=500$) and $0.055$ ($n=1000$), while both Adjusted Plug-in and Bootstrap attained power $1.000$ for certification at $\Delta=0$ and for violation at $\Delta=0.507$.
At the boundary, one-sided certification size was mildly elevated ($0.090$--$0.095$ at $n=1000$, down from $0.159$ at $n=500$ for Bootstrap), reflecting finite-sample skewness and $O(n^{-1})$ bootstrap diagonal-tie shifts that diminish with $n$.

\begin{table}[t]
\centering
\caption{Simulation Study~2(c): Empirical rejection rates at $\alpha=0.05$ for $\varepsilon$-approximate fairness violation ($H_0:\Delta_{2,\nu}(h_0)\le\varepsilon$) and certification ($H_0:\Delta_{2,\nu}(h_0)\ge\varepsilon$) tests with boundary $\varepsilon=0.397$. Rows vary the Stratum~0 mean shift $\mu$ across three truth regimes relative to $\varepsilon$; bold rows mark the exact boundary $\Delta_{2,\nu}(h_0)=\varepsilon$ (nominal size $0.050$).}
\label{tab:study2_eps}
\small
\setlength{\tabcolsep}{4.2pt}
\resizebox{\textwidth}{!}{%
\begin{tabular}{rlrrcccccc}
\toprule
& & & & \multicolumn{3}{c}{Violation ($H_0:\Delta\le\varepsilon$)} & \multicolumn{3}{c}{Certification ($H_0:\Delta\ge\varepsilon$)} \\
\cmidrule(lr){5-7}\cmidrule(lr){8-10}
$n$ & Regime & $\mu$ & $\Delta_{2,\nu}(h_0)$ & Naive & Adj.\ Plug-in & Bootstrap & Naive & Adj.\ Plug-in & Bootstrap \\
\midrule
500 & Fair ($\Delta=0$) & 0.0 & 0.000 & 0.000 & 0.000 & 0.000 & 1.000 & 1.000 & 1.000 \\
 & Compliant ($\Delta<\varepsilon$) & 0.7 & 0.244 & 0.000 & 0.000 & 0.000 & 1.000 & 1.000 & 1.000 \\
 & Compliant ($\Delta<\varepsilon$) & 1.0 & 0.339 & 0.004 & 0.000 & 0.000 & 0.874 & 0.716 & 0.784 \\
\addlinespace[2pt]
 & \textbf{Boundary ($\Delta=\varepsilon$)} & \textbf{1.2} & \textbf{0.397} & \textbf{0.210} & \textbf{0.049} & \textbf{0.028} & \textbf{0.269} & \textbf{0.086} & \textbf{0.159} \\
\addlinespace[2pt]
 & Violating ($\Delta>\varepsilon$) & 1.4 & 0.445 & 0.844 & 0.537 & 0.397 & 0.009 & 0.001 & 0.003 \\
 & Violating ($\Delta>\varepsilon$) & 1.7 & 0.507 & 1.000 & 0.998 & 0.994 & 0.000 & 0.000 & 0.000 \\
\midrule
1000 & Fair ($\Delta=0$) & 0.0 & 0.000 & 0.000 & 0.000 & 0.000 & 1.000 & 1.000 & 1.000 \\
 & Compliant ($\Delta<\varepsilon$) & 0.7 & 0.244 & 0.000 & 0.000 & 0.000 & 1.000 & 1.000 & 1.000 \\
 & Compliant ($\Delta<\varepsilon$) & 1.0 & 0.339 & 0.001 & 0.000 & 0.000 & 0.971 & 0.900 & 0.900 \\
\addlinespace[2pt]
 & \textbf{Boundary ($\Delta=\varepsilon$)} & \textbf{1.2} & \textbf{0.397} & \textbf{0.214} & \textbf{0.055} & \textbf{0.040} & \textbf{0.280} & \textbf{0.090} & \textbf{0.095} \\
\addlinespace[2pt]
 & Violating ($\Delta>\varepsilon$) & 1.4 & 0.445 & 0.958 & 0.831 & 0.740 & 0.000 & 0.000 & 0.000 \\
 & Violating ($\Delta>\varepsilon$) & 1.7 & 0.507 & 1.000 & 1.000 & 1.000 & 0.000 & 0.000 & 0.000 \\
\bottomrule
\end{tabular}%
}
\par\vspace{3pt}
\begin{minipage}{\textwidth}\footnotesize
\textit{Note:} $n$ is the evaluation sample size, $\mu$ is the Stratum~0 mean shift ($P_{10}=\mathcal{N}(\mu,0.3^2)$; Table~\ref{tab:design-s2}), and $\Delta_{2,\nu}(h_0)$ is the population conditional MMD disparity under $\hat{h}_{\mathrm{med}}$.
Violation rejects $H_0:\Delta\le\varepsilon$ if $\hat{L}_{1-\alpha}^{\theta}>\varepsilon^2$; Certification rejects $H_0:\Delta\ge\varepsilon$ if $\hat{U}_{1-\alpha}^{\theta}<\varepsilon^2$ ($\alpha=0.05$).
The three method columns specify how $(\hat{L}_{1-\alpha}^{\theta},\hat{U}_{1-\alpha}^{\theta})$ are constructed:
\emph{Naive} plugs the unadjusted fixed-bandwidth SE $\hat{\sigma}_{\mathrm{or}}/\sqrt{n}$ into $\hat{\theta}_{\mathrm{ad}}\mp z_{1-\alpha}\widehat{\mathrm{SE}}$ (ignoring random $\hat{h}_{\mathrm{med}}$);
\emph{Adj.\ Plug-in} uses the bandwidth-adjusted plug-in SE $\hat{\sigma}_{\mathrm{ad}}/\sqrt{n}$ from \eqref{eq:plugin-var-main}--\eqref{eq:u-kde-main};
\emph{Bootstrap} uses one-sided nonparametric bootstrap quantile bounds $(\hat{\theta}_{\mathrm{ad}}-q_{1-\alpha}^*,\hat{\theta}_{\mathrm{ad}}-q_{\alpha}^*)$ with jointly re-estimated $\hat{h}_{\mathrm{med}}^{*(b)}$ ($B_{\mathrm{boot}}=200$).
Relative to $\varepsilon=0.397$: under Fair/Compliant ($\Delta<\varepsilon$), Violation reports Type~I error ($\le 0.05$ desired) and Certification reports power; at the Boundary ($\Delta=\varepsilon$, bold), both report boundary Type~I error (nominal $0.050$); under Violating ($\Delta>\varepsilon$), Violation reports power and Certification reports Type~I error.
\end{minipage}
\end{table}

\subsubsection*{Study 3: Dimensionality Scaling and Methodological Extensions}

Study~3 benchmarked dimension scaling against Wasserstein/Sinkhorn CDD \citep{ghassemi2025auditing} and evaluated our two methodological extensions across the three designs in Table~\ref{tab:design-s3}.

\begin{table}[!htbp]
\centering
\caption{Simulation Study~3 designs: dimensionality scaling and methodological extensions ($J=2$, empirical marginal weights).}
\label{tab:design-s3}
\footnotesize
\setlength{\tabcolsep}{4pt}
\renewcommand{\arraystretch}{1.15}
\begin{tabularx}{\textwidth}{@{}ll>{\raggedright\arraybackslash}Xll@{}}
\toprule
Task & Goal & Conditional Laws ($P_{aj}$, balanced cells) & $n$ & $(R, B)$ \\
\midrule
\textbf{S3-A} &
\begin{tabular}[t]{@{}l@{}}Dim.\ scaling\\ vs.\ Wass.\ CDD\end{tabular} &
$P_{0j}=\mathcal{N}(\mu_j\mathbf{1}_d,I_d)$ vs.\ $P_{1j}=\mathcal{N}((\mu_j+0.8)\mathbf{1}_d,I_d)$\newline
$\mu_0=0,\;\mu_1=0.5,\; d\in\{1,2,5,10,20\}$ &
$\{200,600\}$ &
\begin{tabular}[t]{@{}l@{}}$R=400$\\ ($80\text{--}400$ Wass.)\end{tabular} \\
\addlinespace[4pt]
\textbf{S3-B} &
\begin{tabular}[t]{@{}l@{}}Multi-group\\ (Prop.~\ref{prop:multigroup})\end{tabular} &
$K\in\{3,4\}$, $p_{aj}=\frac{1}{2K}$; $H_0$: fair across $K$ groups\newline
$H_1$: scale shift ($j=0$); $+1.8$ shift on group $K\!-\!1$ ($j=1$) &
$\{600,1200\}$ &
\begin{tabular}[t]{@{}l@{}}$R=600$ ($300$ $H_0$)\\ $B_{\mathrm{perm}}=199$\end{tabular} \\
\addlinespace[4pt]
\textbf{S3-C} &
\begin{tabular}[t]{@{}l@{}}Stratum $\hat{h}_j$\\ (Prop.~\ref{prop:strat-bw})\end{tabular} &
$j=0$: $\mathcal{N}(0,0.2^2)$ vs.\ $\mathcal{N}(\delta,0.2^2)$, $\delta\in[0,0.30]$\newline
$j=1$: $\mathcal{N}(0,5.0^2)$ (fair; $25\times$ scale contrast) &
$400$ &
\begin{tabular}[t]{@{}l@{}}$R=400$\\ $B_{\mathrm{perm}}=299$\end{tabular} \\
\bottomrule
\end{tabularx}
\par\vspace{3pt}
\begin{minipage}{\textwidth}\footnotesize
\textit{Note:} All three tasks use empirical marginal weights $\hat{w}_j=n_{\cdot j}/n$ and balanced cell probabilities ($p_{aj}=0.25$ for binary $A$; $p_{aj}=\frac{1}{2K}$ in S3-B). In S3-A, $W_1(P_{0j},P_{1j})=0.8\sqrt{d}$ exactly.
\end{minipage}
\end{table}

\begin{figure}[t]
  \centering
  \includegraphics[width=0.92\textwidth]{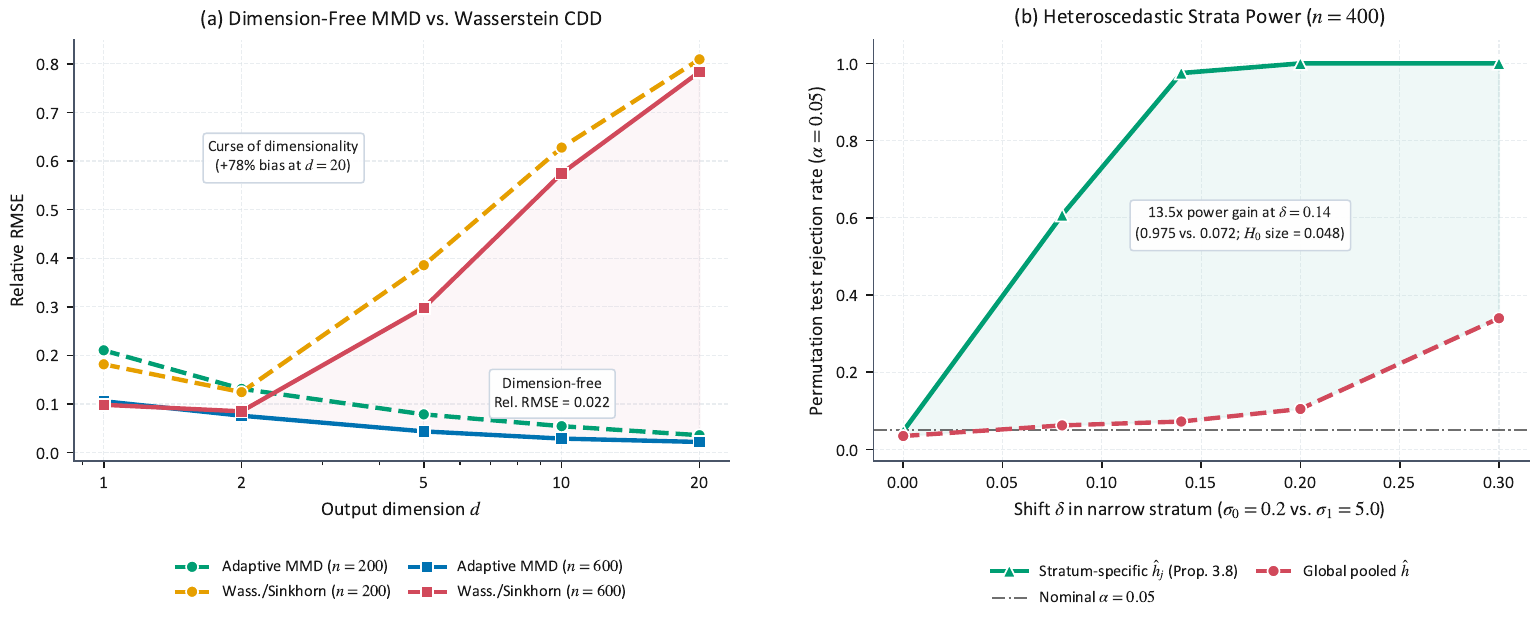}
  \caption{Simulation Study~3: (a) relative RMSE across output dimension $d\in\{1,\dots,20\}$ for Adaptive MMD versus Wasserstein/Sinkhorn CDD; (b) permutation power under $25\times$ heteroscedastic strata ($n=400$) comparing global $\hat{h}$ with stratum-specific $\hat{h}_j$ (Proposition~\ref{prop:strat-bw}).}
  \label{fig:study3}
\end{figure}

In S3-A, Wasserstein and MMD achieved similar relative RMSE at $d=1$ and $n=600$ ($0.098$ vs.\ $0.106$; Figure~\ref{fig:study3}(a), Table~\ref{tab:study3} Panel~A).
As dimension grew to $d=10$ and $d=20$, Wasserstein/Sinkhorn relative RMSE surged to $0.574$ and $0.783$ due to $+57\%$ to $+78\%$ dimension-induced bias, whereas Adaptive MMD maintained low relative RMSE ($0.029$ at $d=10$; $0.022$ at $d=20$) and accurate 93.2\%--95.8\% CI coverage throughout.

In S3-B (multi-group aggregation with $K\in\{3,4\}$, Proposition~\ref{prop:multigroup}), Adjusted Plug-in achieved accurate SE ratios ($0.98$--$1.03$), 94.2\%--95.8\% CI coverage, and well-controlled null permutation Type~I errors ($0.034$--$0.078$; Table~\ref{tab:study3}, Panel~B).
Finally, in S3-C ($25\times$ heteroscedastic scale contrast between a narrow shifted stratum and a wide fair stratum, Proposition~\ref{prop:strat-bw}), a global pooled bandwidth was dominated by the wide stratum and achieved only $0.072$ power at $\delta=0.14$ (Figure~\ref{fig:study3}(b)), whereas stratum-specific $\hat{h}_j$ raised detection power over 13-fold to $0.975$ at $\delta=0.14$ and $1.000$ at $\delta=0.20$, while preserving exact $H_0$ size ($0.048$ at $\delta=0$) and accurate 93.0\%--94.8\% adjusted CI coverage.

\begin{table}[t]
\centering
\caption{Simulation Study~3: (Top) Dimension scaling of Adaptive MMD versus Wasserstein/Sinkhorn CDD at $n=600$; (Bottom) Multi-group extension (Proposition~3.7) with $K\in\{3,4\}$ protected groups showing SE ratio, 95\% CI coverage (\%), and $H_0$ permutation Type~I error ($\alpha=0.05$).}
\label{tab:study3}
\small
\setlength{\tabcolsep}{4.5pt}
\resizebox{\textwidth}{!}{%
\begin{tabular}{lccccc}
\toprule
\multicolumn{6}{l}{\textit{Panel A: Dimension Scaling ($n=600$)}} \\
Dimension $d$ & MMD Rel.\ RMSE & MMD Naive 95\% Cov & MMD Adj.\ 95\% Cov & Wass.\ Rel.\ RMSE & Wass.\ Rel.\ Bias \\
\midrule
$d=1$ & 0.1056 & 95.8\% & 95.8\% & 0.0982 & -0.001 \\
$d=2$ & 0.0758 & 93.8\% & 93.2\% & 0.0847 & -0.053 \\
$d=5$ & 0.0435 & 95.5\% & 94.5\% & 0.2978 & +0.295 \\
$d=10$ & 0.0287 & 95.8\% & 95.2\% & 0.5744 & +0.574 \\
$d=20$ & 0.0217 & 94.5\% & 94.2\% & 0.7833 & +0.783 \\
\midrule
\multicolumn{6}{l}{\textit{Panel B: Multi-Group Pairwise Aggregation (Proposition~3.7)}} \\
Setting & Sample size $n$ & SE Ratio & Naive 95\% Cov & Adj.\ 95\% Cov & $H_0$ Perm.\ Size \\
\midrule
$K=3$ & 600 & 0.98 & 93.7\% & 94.2\% & 0.034 \\
$K=3$ & 1200 & 1.00 & 94.5\% & 95.5\% & 0.078 \\
$K=4$ & 600 & 1.03 & 94.2\% & 95.3\% & 0.041 \\
$K=4$ & 1200 & 1.03 & 95.2\% & 95.8\% & 0.044 \\
\bottomrule
\end{tabular}%
}
\par\vspace{3pt}
\begin{minipage}{\textwidth}\footnotesize
\textit{Note:} Rel.\ RMSE and Rel.\ Bias denote relative RMSE and relative bias normalized by the population target; Naive 95\% Cov and Adj.\ 95\% Cov denote empirical 95\% CI coverage (\%) for fixed-bandwidth Naive and Adjusted Plug-in intervals; Wass.\ denotes Wasserstein/Sinkhorn CDD \citep{ghassemi2025auditing}; SE Ratio is $\overline{\widehat{\mathrm{SE}}}/\mathrm{SD}_{\mathrm{MC}}$; $H_0$ Perm.\ Size is the empirical Type~I error of the within-stratum permutation test at $\alpha=0.05$.
\end{minipage}
\end{table}

\subsection{Real-Data Fairness Audits}
\label{sec:real-data}

We evaluated our auditing framework on four fairness benchmarks spanning continuous regression, continuous risk probabilities, and a deployed criminal-justice scoring instrument.
Across these datasets, we benchmarked adaptive conditional MMD inference against four baselines: conditional mean disparities (testing whether distributional auditing captures biases missed by first-moment debiasing), naive fixed-bandwidth intervals (checking when bandwidth variance adjustment widens intervals without inflating uncertainty elsewhere), point-only Wasserstein CDD \citep{ghassemi2025auditing} and standalone exact $p$-values (illustrating the complementarity of exact testing and $\varepsilon$-certification), and fixed-bandwidth ($h=1$) MMD (verifying unit invariance alongside multi-group and heteroscedastic extensions).
For continuous regression, we used the cleaned Law School (LSAC) benchmark \citep{wightman1998lsac,lequy2022survey} ($N=20{,}798$ complete student records; 80\% train / 20\% audit, $n=4{,}160$) and the 2018 California ACS Folktables dataset \citep{ding2021retiring} ($N=195{,}665$ working adults extracted from the U.S.\ Census Bureau ACS PUMS under the \texttt{ACSIncome} filter; $30{,}000$ train; held-out audit $n=3{,}500$ for binary sex and $n=6{,}000$ for $K=4$ racial groups: White, Asian, Black, Other).
On Law School, nonlinear Random-Fourier-Feature (RFF) ridge models predicted standardized first-year GPA (\texttt{zfygpa}, 1D) and joint GPA (\texttt{(zfygpa, zgpa)}, 2D, $n=2{,}500$) without race, audited for CDP across binary race (White vs.\ Non-White) conditioned on law-school tier ($J=6$).
On ACS Folktables, RFF ridge regression predicted annual income in USD across four education tiers ($J=4$) whose outcome standard deviations spanned a $3\times$ range (\$42.6k to \$130.3k).

For classification risk probabilities and operational risk scores, we analyzed the UCI Adult benchmark \citep{becker1996adult} (official split after removing missing entries: $30{,}162$ train, $n=3{,}500$ sampled from the $15{,}060$ held-out test records) and the ProPublica-filtered COMPAS cohort \citep{angwin2016machine,larson2016how} ($N=6{,}172$).
On Adult, L2-regularized RFF logistic regression generated continuous risk probabilities $S=\hat{p}(X)\in(0,1)$ without sex or race, audited across sex under both CDP (four education tiers) and Equalized Odds ($Y\in\{0,1\}$).
On COMPAS, we first audited the deployed 10-level \texttt{decile\_score} for Equalized Odds ($C=\texttt{two\_year\_recid}$) across binary race ($n=5{,}278$) and $K=3$ groups (African-American, Caucasian, Hispanic; $n=5{,}787$); because discrete deciles violate Assumption~\ref{assump:A3}(a), we applied the density-free RMS rule $\hat{h}_{\mathrm{rms}}$.
We then audited held-out continuous recidivism probability predictions ($n=2{,}639$, 50/50 split) under the median heuristic.

\begin{figure}[t]
  \centering
  \includegraphics[width=\textwidth]{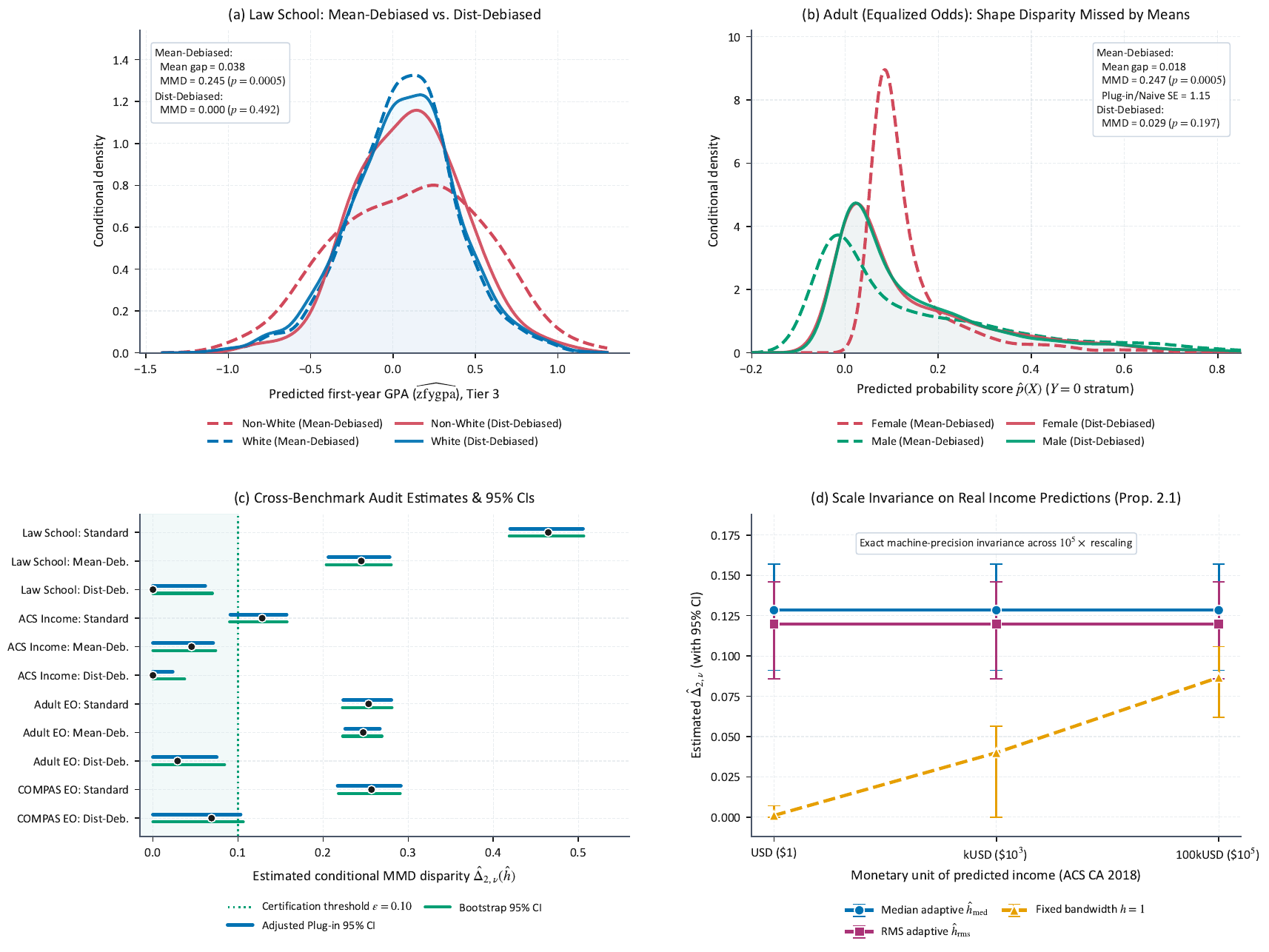}
  \caption{Held-out real-data fairness audits: (a) Law School Tier~3 predicted GPA densities after mean versus distributional debiasing; (b) Adult ($Y=0$) risk-probability densities revealing shape disparity missed by conditional means; (c) cross-benchmark $\hat{\Delta}_{2,\nu}(\hat{h})$ with Adjusted Plug-in and Bootstrap 95\% CIs against $\varepsilon=0.10$; (d) empirical scale invariance on ACS income predictions (Proposition~\ref{prop:invariance}).}
  \label{fig:real_data}
\end{figure}

To separate first-moment parity from full distributional parity, we audited three fixed models on each held-out split: \textbf{Standard} (unconstrained prediction), \textbf{Mean-Debiased} (within-stratum mean alignment fit on the training split), and \textbf{Dist-Debiased} (within-stratum quantile barycenter transport fit on the training split, following \citealp{chzhen2020fair}).
Unless noted otherwise, all audits used $B=1999$ within-stratum permutations and $B=300$--$400$ bootstrap resamples under empirical marginal weights (Tables~\ref{tab:real_main}--\ref{tab:real_ext}, Figure~\ref{fig:real_data}).

\begin{table}[t]
\centering
\caption{Real-data conditional fairness audits on held-out evaluation splits across four benchmarks (empirical marginal weights). Reported are $\hat{\Delta}_{2,\nu}(\hat{h})$, Naive / Adjusted Plug-in / Bootstrap 95\% CIs, exact within-stratum permutation $p$-value ($B=1999$), minimum 95\%-certified tolerance $\varepsilon^*$ (Bootstrap), conditional mean disparity, and Wasserstein CDD \citep{ghassemi2025auditing}.}
\label{tab:real_main}
\scriptsize
\setlength{\tabcolsep}{3.2pt}
\resizebox{\textwidth}{!}{%
\begin{tabular}{llcccccccc}
\toprule
Dataset (Task) & Model & $\hat{\Delta}_{\mathrm{ad}}$ & Naive 95\% CI & Adj.\ Plug-in 95\% CI & Bootstrap 95\% CI & $p_{\mathrm{perm}}$ & $\varepsilon^*$ & Mean Gap & Wass.\ CDD \\
\midrule
Law School (CDP, 1D) & Standard & 0.465 & [0.420, 0.505] & [0.420, 0.505] & [0.419, 0.506] & 0.0005 & 0.500 & 0.410 & 0.403 \\
 & Mean-Debiased & 0.245 & [0.206, 0.278] & [0.206, 0.278] & [0.204, 0.280] & 0.0005 & 0.275 & 0.038 & 0.144 \\
 & Dist-Debiased & 0.000 & [0.000, 0.061] & [0.000, 0.061] & [0.000, 0.070] & 0.4915 & 0.064 & 0.031 & 0.042 \\
\midrule
ACS CA 2018 (CDP, Sex) & Standard & 0.128 & [0.091, 0.157] & [0.091, 0.157] & [0.090, 0.158] & 0.0005 & 0.153 & 10.56k & 8.89k \\
 & Mean-Debiased & 0.045 & [0.000, 0.071] & [0.000, 0.071] & [0.000, 0.074] & 0.0245 & 0.070 & 0.89k & 3.07k \\
 & Dist-Debiased & 0.000 & [0.000, 0.023] & [0.000, 0.023] & [0.000, 0.037] & 0.8590 & 0.032 & 0.97k & 1.79k \\
\midrule
Adult (CDP, Prob.) & Standard & 0.445 & [0.412, 0.476] & [0.413, 0.475] & [0.413, 0.475] & 0.0005 & 0.470 & 0.204 & 0.189 \\
 & Mean-Debiased & 0.355 & [0.332, 0.376] & [0.329, 0.379] & [0.328, 0.380] & 0.0005 & 0.376 & 0.025 & 0.134 \\
 & Dist-Debiased & 0.034 & [0.000, 0.068] & [0.000, 0.068] & [0.000, 0.073] & 0.1360 & 0.068 & 0.023 & 0.023 \\
\midrule
Adult (EO, Prob.) & Standard & 0.254 & [0.223, 0.281] & [0.224, 0.280] & [0.223, 0.281] & 0.0005 & 0.277 & 0.107 & 0.105 \\
 & Mean-Debiased & 0.247 & [0.229, 0.264] & [0.226, 0.267] & [0.223, 0.269] & 0.0005 & 0.266 & 0.018 & 0.090 \\
 & Dist-Debiased & 0.029 & [0.000, 0.075] & [0.000, 0.075] & [0.000, 0.084] & 0.1965 & 0.078 & 0.014 & 0.013 \\
\midrule
COMPAS (EO, Decile) & Deployed (RMS) & 0.241 & [0.214, 0.265] & [0.215, 0.265] & [0.215, 0.265] & 0.0005 & 0.261 & 1.400 & 1.394 \\
\midrule
COMPAS (EO, Prob.) & Standard & 0.257 & [0.217, 0.291] & [0.217, 0.291] & [0.218, 0.291] & 0.0005 & 0.285 & 0.102 & 0.102 \\
 & Mean-Debiased & 0.072 & [0.025, 0.099] & [0.025, 0.099] & [0.020, 0.100] & 0.0005 & 0.096 & 0.029 & 0.035 \\
 & Dist-Debiased & 0.069 & [0.000, 0.103] & [0.000, 0.103] & [0.000, 0.106] & 0.0015 & 0.101 & 0.029 & 0.031 \\
\bottomrule
\end{tabular}%
}
\par\vspace{3pt}
\begin{minipage}{\textwidth}\footnotesize
\textit{Note:} CDP and EO denote conditional demographic parity and equalized odds; Prob.\ and Decile denote continuous risk probabilities and 10-level ordinal scores (audited with $\hat{h}_{\mathrm{rms}}$). $\hat{\Delta}_{\mathrm{ad}}$ is the adaptive MMD point estimate; Naive, Adj.\ Plug-in, and Bootstrap 95\% CIs use fixed-bandwidth, empirical-influence-function, and nonparametric-bootstrap SEs, respectively; $p_{\mathrm{perm}}$ is the exact within-stratum permutation $p$-value ($B=1999$); $\varepsilon^*$ is the minimum 95\%-certified tolerance (Bootstrap); Mean Gap is the weighted conditional mean difference; Wass.\ CDD is Wasserstein CDD \citep{ghassemi2025auditing}. For ACS CA 2018, Mean Gap and Wass.\ CDD are reported in thousands of USD (k), whereas MMD is unit-invariant.
\end{minipage}
\end{table}

\begin{table}[t]
\centering
\caption{Real-data methodological extensions: 2D multivariate regression, alternative reference weights \citep{ghassemi2025auditing}, multi-group attributes ($K\in\{3,4\}$, Proposition~3.7), and stratum-specific bandwidths (Proposition~3.8).}
\label{tab:real_ext}
\small
\setlength{\tabcolsep}{4.5pt}
\resizebox{\textwidth}{!}{%
\begin{tabular}{lcccccc}
\toprule
Audit Setting & $n$ & $\hat{\Delta}_{\mathrm{ad}}$ & Adj.\ Plug-in 95\% CI & Bootstrap 95\% CI & $p_{\mathrm{perm}}$ & $\varepsilon^*$ \\
\midrule
Law School 2D GPA ($d=2$, Standard) & 2500 & 0.443 & [0.386, 0.494] & [0.388, 0.492] & 0.0005 & 0.485 \\
Law School 2D GPA ($d=2$, Mean-Deb.) & 2500 & 0.266 & [0.214, 0.309] & [0.210, 0.311] & 0.0005 & 0.304 \\
Law School 2D GPA ($d=2$, Dist-Deb.) & 2500 & 0.042 & [0.000, 0.097] & [0.000, 0.106] & 0.2315 & 0.098 \\
Law School 1D (Uniform weights) & 4160 & 0.434 & [0.380, 0.482] & [0.375, 0.486] & 0.0005 & 0.478 \\
Law School 1D (Balanced weights) & 4160 & 0.460 & [0.416, 0.500] & [0.413, 0.503] & 0.0005 & 0.496 \\
ACS Sex (Stratum-specific $\hat{h}_j$, Prop.\ 3.8) & 3500 & 0.132 & [0.094, 0.162] & [0.093, 0.162] & 0.0005 & 0.158 \\
ACS Race ($K=4$, Global $\hat{h}$, Prop.\ 3.7) & 6000 & 0.094 & [0.027, 0.130] & [0.024, 0.131] & 0.0010 & 0.126 \\
ACS Race ($K=4$, Stratum-specific $\hat{h}_j$) & 6000 & 0.099 & [0.041, 0.134] & [0.000, 0.141] & 0.0010 & 0.136 \\
COMPAS Decile ($K=3$, RMS $\hat{h}_{\mathrm{rms}}$) & 5787 & 0.225 & [0.196, 0.250] & [0.196, 0.250] & 0.0005 & 0.246 \\
\bottomrule
\end{tabular}%
}
\par\vspace{3pt}
\begin{minipage}{\textwidth}\footnotesize
\textit{Note:} $n$ is the held-out audit sample size; $\hat{\Delta}_{\mathrm{ad}}$, Adj.\ Plug-in 95\% CI, Bootstrap 95\% CI, $p_{\mathrm{perm}}$ ($B=1999$), and $\varepsilon^*$ are defined as in Table~\ref{tab:real_main}. Mean-Deb.\ and Dist-Deb.\ denote within-stratum mean-aligned and distribution-aligned models; $\hat{h}$ and $\hat{h}_j$ denote global and stratum-specific median bandwidths; $\hat{h}_{\mathrm{rms}}$ denotes the density-free RMS bandwidth.
\end{minipage}
\end{table}

\paragraph{Distributional Disparities Missed by Conditional Means.}
Comparing conditional MMD against the Mean Gap column of Table~\ref{tab:real_main} shows that mean-only debiasing leaves severe distributional disparities undetected across all three trained-model benchmarks.
On Law School 1D, Mean-Debiased cut the conditional mean gap by 90.7\% ($0.410 \to 0.038$), yet conditional MMD remained highly significant ($\hat{\Delta}_{\mathrm{ad}}=0.245$, Bootstrap 95\% CI $[0.204, 0.280]$, $p_{\mathrm{perm}}=0.0005$); within Tier~3, Non-White predictions stayed visibly more dispersed than White predictions despite matched means (Figure~\ref{fig:real_data}(a)).
On Adult Equalized Odds, Mean-Debiased cut the mean gap by 83\% ($0.107 \to 0.018$), while MMD barely moved ($0.254 \to 0.247$, $p_{\mathrm{perm}}=0.0005$; Figure~\ref{fig:real_data}(b)).
Similarly, reducing the ACS Income mean gap by 91.5\% (\$10.56k $\to$ \$0.89k) still left statistically significant distributional disparity ($p_{\mathrm{perm}}=0.0245$).
By contrast, Dist-Debiased eliminated these higher-order differences on Law School ($p_{\mathrm{perm}}=0.4915$, $\varepsilon^*=0.064$), ACS ($p_{\mathrm{perm}}=0.8590$, $\varepsilon^*=0.032$), and Adult CDP/EO ($p_{\mathrm{perm}}=0.1360/0.1965$, $\varepsilon^*=0.068/0.078$), showing that the audit cleanly distinguishes full distributional fairness from mean-only alignment.

\paragraph{Bandwidth-Aware Versus Naive Uncertainty Quantification.}
Contrasting the Adjusted Plug-in and Bootstrap 95\% CI columns against the Naive 95\% CI column in Table~\ref{tab:real_main} clarifies when bandwidth and weight variance corrections matter in practice.
As predicted by the variance decomposition~\eqref{eq:var-decomp}, the adjustment is largest when $|\theta'(h_0)|$ is substantial, such as equal-mean heteroscedastic score distributions.
On Adult Mean-Debiased, this heightened bandwidth sensitivity caused the Adjusted Plug-in SE to exceed the Naive SE by 11\% under CDP (CI $[0.329, 0.379]$ vs.\ Naive $[0.332, 0.376]$) and 15\% under EO (CI $[0.226, 0.267]$ vs.\ Naive $[0.229, 0.264]$), while Bootstrap intervals widened by 16\%--31\% ($[0.223, 0.269]$ under EO).
Conversely, where $|\theta'(h_0)|$ was small (such as Law School Standard and COMPAS Deployed), Adjusted Plug-in, Bootstrap, and Naive intervals closely coincided, confirming that the proposed correction avoids anti-conservative intervals in sensitive regimes without spuriously inflating uncertainty elsewhere.

\paragraph{Complementarity of Exact Testing and $\varepsilon$-Certification.}
Pairing Track~1 exact testing with Track~2 $\varepsilon$-certification addresses a core limitation of both standalone $p$-values and point-only disparity metrics such as Wasserstein CDD \citep{ghassemi2025auditing}, which offer no confidence bounds or hypothesis tests in Table~\ref{tab:real_main}.
On COMPAS continuous risk probabilities, Dist-Debiased lowered $\hat{\Delta}_{\mathrm{ad}}$ from $0.257$ to $0.069$, yet Track~1 still rejected the exact-fairness null $H_0:\Delta_{2,\nu}(h_0)=0$ ($p_{\mathrm{perm}}=0.0015$) because finite-sample transport fit on the training split left slight out-of-sample residual disparity.
Relying on an exact $p$-value alone would therefore flag this near-fair model identically to the unconstrained model ($\hat{\Delta}_{\mathrm{ad}}=0.257$, $p_{\mathrm{perm}}=0.0005$).
Track~2 resolves this binary verdict via the 95\% upper certification bound $\varepsilon^*=0.101$: for any regulatory tolerance $\varepsilon\ge 0.11$, the audit rejects the non-compliance null $H_0^{\mathrm{cert}}:\Delta_{2,\nu}(h_0)\ge\varepsilon$ at level $\alpha=0.05$ and certifies $\varepsilon$-approximate fairness (Figure~\ref{fig:real_data}(c)).

\paragraph{Scale Invariance, Wasserstein Comparison, and Methodological Extensions.}
Finally, the ACS rescaling experiment and Table~\ref{tab:real_ext} highlight practical advantages over both fixed-bandwidth MMD and scale-dependent Wasserstein CDD.
On ACS predicted incomes, rescaling outputs across USD, kUSD, and 100kUSD caused fixed-bandwidth ($h=1$) MMD to vary 81-fold ($0.0011 \to 0.0400 \to 0.0867$), masking disparity in raw USD (Figure~\ref{fig:real_data}(d), Table~S1); Wasserstein CDD likewise scales linearly with monetary units (reported in thousands of USD in Table~\ref{tab:real_main}, e.g., $8.89\text{k}$ for Standard).
By contrast, both adaptive Median ($0.1284$, CI $[0.0911, 0.1571]$) and RMS ($0.1198$, CI $[0.0858, 0.1461]$) estimates and confidence intervals remained invariant to machine precision, confirming Proposition~\ref{prop:invariance}.
Table~\ref{tab:real_ext} further confirms that valid inference extends smoothly beyond one-dimensional binary-group audits to 2D Law School GPA regression, Uniform and Balanced weights, stratum-specific bandwidths across heteroscedastic ACS education tiers, and multi-group audits for $K=4$ ACS racial groups ($\hat{\Delta}_{\mathrm{ad}}=0.094$, $p_{\mathrm{perm}}=0.0010$) and $K=3$ COMPAS groups under the density-free RMS rule ($\hat{\Delta}_{\mathrm{ad}}=0.225$, $p_{\mathrm{perm}}=0.0005$).

\section{Discussion and Conclusion}
\label{sec:discussion}

We established a two-regime asymptotic and inferential framework for adaptive-bandwidth conditional MMD fairness auditing, showing that bandwidth and weight estimation alter first-order variance under unfairness ($H_1$) while vanishing at rate $O_p(n^{-3/2})$ under exact conditional fairness ($H_0$).
In practice, auditors should pair the single-kernel-matrix within-stratum permutation test (Theorem~\ref{thm:tests}(a)) for exact fairness with monotonically transformed squared-scale bootstrap intervals~\eqref{eq:root-ci-main} for $\varepsilon$-fairness auditing under the median heuristic, avoiding auxiliary density tuning.
When rapid closed-form inference is needed or outputs are discrete ordinal scores, the RMS rule offers consistent, density-free plug-in standard errors.
Whenever outcome scales differ markedly across conditioning strata, stratum-specific bandwidths $\hat{h}_j$ (Proposition~\ref{prop:strat-bw}) should replace a single pooled bandwidth so high-variance strata do not mask narrow-stratum disparities.

Four boundaries of the present framework point to natural extensions.
Assumption~\ref{assump:A1} restricts conditioning variables to finite discrete strata, so handling continuous conditioning covariates $C\in\R^p$ will require kernel-weighted conditional mean embeddings.
In addition, extending smooth quadratic and pairwise aggregation to worst-stratum ($q=\infty$) or worst-pair disparities introduces non-differentiability at ties, calling for directional bootstrap methods \citep{fang2019inference}.
Our analysis also targets a fixed deployed model on an independent audit sample; incorporating model-training randomness via cross-fitted U-statistics would enable joint training and certification.
Finally, replacing exact $O(n^2)$ U-statistics with incomplete or block estimators offers a scalable route for massive audit logs exceeding $n=10^5$ observations.

\section*{Supplementary Material}
The online Supplementary Material contains complete proofs of Propositions~\ref{prop:invariance}--\ref{prop:binary}, Theorems~\ref{thm:oracle-h1}--\ref{thm:tests}, Lemmas~\ref{lem:remainder-main}--\ref{lem:bw-if-main}, and Propositions~\ref{prop:multigroup}--\ref{prop:strat-bw}; vectorized implementation details and an execution flowchart for Algorithm~\ref{alg:audit} (Section~S4 and Figure~S1); and additional numerical tables for Studies~2--3 and the ACS scale-invariance experiment (Section~S5). Reproducible Python code for all simulations and real-data audits is available in the companion code repository.

\bibliographystyle{plainnat}
\bibliography{references}

\end{document}